\documentclass{article}
\usepackage{microtype}
\usepackage{graphicx}
\usepackage{booktabs}
\usepackage[hyperfootnotes=false]{hyperref}

\usepackage[preprint]{icml2027}
\hypersetup{pdfsubject={Preprint}}
\usepackage{amsmath,amssymb,mathtools,amsthm}
\usepackage[capitalize,noabbrev]{cleveref}
\newtheorem{theorem}{Theorem}
\newtheorem{lemma}[theorem]{Lemma}
\newtheorem{proposition}[theorem]{Proposition}
\newtheorem{corollary}[theorem]{Corollary}
\newcommand{\E}{\mathbb E}
\newcommand{\ind}{\mathbf{1}}
\newcommand{\R}{\mathbb R}
\newcommand{\F}{\mathcal F}
\newcommand{\good}{\mathcal G}
\newcommand{\err}{\mathcal E}
\newcommand{\DD}{\mathrm{DD}}
\newcommand{\zs}{\mathrm{ZSDC}}
\newcommand{\proj}{\mathrm{Proj}}
\newcommand{\supp}{\operatorname{supp}}
\newcommand{\erase}{\widehat\alpha}
\newcommand{\var}{\operatorname{Var}}

\newcommand{\norm}[1]{\lVert #1\rVert}
\icmltitlerunning{After the First Misread: Local Error Propagation in Rewritable Associative Memory}
\begin{document}
\lefthyphenmin=2 \righthyphenmin=3\relax
\twocolumn[
\icmltitle{After the First Misread: Local Error Propagation\texorpdfstring{\\}{ }in Rewritable Associative Memory}
\begin{icmlauthorlist}
\icmlauthor{Yucheng Xiao}{csu}
\end{icmlauthorlist}
\icmlaffiliation{csu}{School of Automation, Central South University, Changsha, China}
\icmlcorrespondingauthor{Yucheng Xiao}{1276192573@qq.com}
\icmlkeywords{Associative memory, online learning, error propagation, fast weights}
\vskip 0.3in
]
\printAffiliationsAndNotice{}
\begin{abstract}
When an associative memory overwrites a value, it may have to retrieve the old value to subtract it. A wrong prediction then changes what the memory will read next. We study a single matrix storing $\lfloor d^2/(54\log d)\rfloor$ random keys with $d$ random codewords under uniform random overwrites. Although the fraction of misclassified keys stays vanishingly small over a common superpolynomial horizon with high probability, hard subtraction incurs $\Theta(d)$ expected errors on the first misread key's next $d$ visits. A first error within $d^5$ edits is rare at this load. Two signed rules use anomalously negative scores to restore a mistakenly subtracted codeword and incur $O_\tau(1)$ expected errors after the same fault for any fixed threshold $\tau\in[1/2,1)$. The separation holds from clean initialization for fixed $\tau\in[.62,1)$. Fractional nonnegative subtraction can also suppress repeated errors while a residual persists.
\end{abstract}
\section{Introduction}

Suppose a key stores label $s$ and a request replaces it with $s'$. The memory must first decide what to remove. If it reads back $b\ne s$, subtracting the association with $b$ leaves the old value in place and depresses the score for $b$. Both traces can persist even when a subsequent overwrite reads the correct label.

\begin{figure}[t]
\centering
\includegraphics[width=.98\columnwidth]{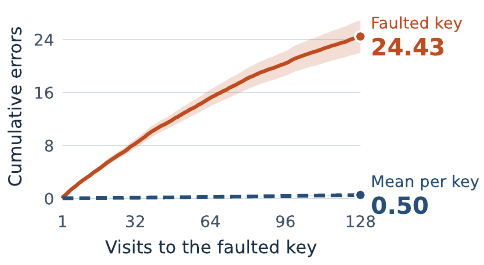}
\caption{Cumulative DD errors after the first misread ($d=128$, $N=129$). At each subsequent visit we score the faulted key and the fraction of the dictionary misread at the same time. Lines average 120 runs. Shading gives pointwise 95\% intervals from 10,000 bootstrap resamples of runs. The band for the dictionary mean is narrower than the line.}
\label{fig:intro}
\end{figure}

How many more wrong answers will this key receive? A dictionary-wide accuracy measurement gives little guidance. In a 128-dimensional experiment, the key involved in the first error was misread on $19.09\%$ of its next 128 visits. At precisely those times the mean error across keys was $0.39\%$ (\cref{fig:intro}). Each visit rewrote the key again. The errors thus persisted through many changes of the desired answer.

We count wrong predictions on the next $d$ visits to this key, even if it appears to recover in the meantime. To compare repairs we copy the state immediately after the first mistaken write and give every copy the same future requests. No writer is told which key failed. A rule that always subtracts the highest-scoring codeword repeatedly chooses between the surviving old association and the current one. With a frozen background, the weaker competitor survives and becomes progressively less likely to win. Writes to other keys refresh the interference and can reverse this ordering often enough for the expected error count to grow linearly with $d$.

The low score offers a way out. A writer can add back the mistakenly subtracted component while removing both positive peaks. We analyze two such signed corrections and prove a bounded expected error count even as $d$ grows. All three rules keep the fraction of incorrect keys small over the same horizon. We also run each rule from initialization to separate the timing of a first error from the cost of writing it back.

Splitting a nonnegative subtraction across competing peaks can restore accurate predictions while the negative trace persists, separating prediction accuracy from exact repair time.

\subsection{Relation to prior work}

\paragraph{Reading before rewriting.}
A linear delta update subtracts the retrieved vector $S^\top k_i$ \citep{schlag}. Even in a clean sum, this vector contains contributions from other keys. For independent spherical keys their expected squared interference is $(N-1)/d$, which grows when $N\gg d$. A discrete codebook lets the writer identify a label without accurately reconstructing the entire vector.

\citet[Sec.~4.3]{liu} clean up the retrieved binding before subtraction and measure recall across repeated overwrites. We call the hard outer-product variant denoised differencing (DD). \citet[Sec.~7 and Table~21]{hu} express old-value estimation errors as residual outer products, check the self-readout identity, and measure how injected old-value noise affects retention of untouched facts. We track the key selected by an endogenous first misread, where each subsequent readout selects which component of the residual survives as background writes refresh the interference.

\paragraph{Retrieval and repeated errors.}
Static analyses quantify the effect of interference on retrieval from a fixed set of associations \citep{cab,barn,gior}. Iterative decoding can remove estimated components from a superposition \citep{kley}. When a decoder writes its choice back, it also changes the distribution of its next input. Decision-feedback equalizers provide one precedent for studying error bursts \citep{zhou}. Adaptive membership filters address repeated false positives on a small set of queries \citep{bender,kop}. Here the target changes at each visit, no one tells the memory that its answer was wrong, and the key of interest is selected by the first failure of a coupled stochastic process. 
 
\paragraph{Information available to the writer.}
Unlike explicit record deletion \citep{unwrite}, an overwrite here supplies only the key and replacement value. Whereas some architectures keep auxiliary memory \citep{cui} or attend to past writes during training \citep{goo}, this writer keeps $S$ as its sole mutable state and uses the current readout to decide whether a low score reflects an earlier mistaken subtraction.
\section{Rewriting by self-readout}\label{sec:model}

There are $N$ fixed unit keys $k_i\in\R^d$ ($d\ge3$) and a shared codebook $V=[v_1,\ldots,v_C]$ of $C\ge3$ unit vectors in $\R^d$. We set $C=d$ for the theory. Experiments also vary $C$ independently, keeping the same score thresholds. Write $y(i)$ for the current label of key $i$ and $e_s$ for the $s$th coordinate vector. Initially
\[
 S=\sum_{i=1}^N k_i v_{y(i)}^\top .
\]
On a request to replace the value at $i$, the memory computes $g=V^\top S^\top k_i$. The prediction is the index of the largest score. We use $r_1,r_2,r_-$ for the top, second and last \emph{distinct indices} in a fixed tie-broken ordering, and abbreviate their scores by $g_1,g_2,g_-$. Having chosen an erasure vector $\erase(g)$, the memory writes label $s'$ via
\begin{equation}\label{eq:edit}
 S^+=S+k_i(v_{s'}-V\erase)^\top .
\end{equation}
The key is supplied with the request. The only mutable state needed between requests is $S$. The codebook and query interface are common to all methods. None of the three rules sees the true old label $s=y(i)$ or an indication of whether its prediction was correct. With $C$ codewords the full score calculation costs $O(d^2+dC)$ arithmetic operations. The choices below take one further scan and combine at most three codewords.

\subsection{Three choices of what to erase}

DD always uses $h_0=e_{r_1}$, matching the feature-difference update of a multiclass perceptron on features $k_i v_r^\top$ \citep{collins}. Here the evaluator scores the prediction against the unknown old label $s$ before $s'$ arrives, and even a correct read requires modifying $S$ whenever $s'\ne s$. Standard mistake bounds and tracking bounds for moving comparators \citep{herb} address a different loss.

Consider two additional candidates
\[
 h_1=e_{r_1}+e_{r_2}-e_{r_-},\qquad
 h_2=2e_{r_1}-e_{r_-}.
\]
All three have coordinate sum one. The minus sign in $h_1$ or $h_2$ adds back a previously subtracted component in \cref{eq:edit}. We study two ways of deciding when the evidence for this component is strong enough.

\paragraph{Zero-sum dipole correction (ZSDC).}
Use $h_1$ if both $g_2>\tau$ and $g_-<-\tau$. Otherwise use $h_0$. The two thresholds require evidence of opposite signs.

\paragraph{Penalized projection (Proj).}
Select $h_0,h_1,h_2$ by maximizing, respectively,
\begin{equation}\label{eq:profit}
 0,\quad g_2-g_--2\tau,\quad g_1-g_--1-2\tau .
\end{equation}
Break ties in the listed order. The distance is measured in the $C$-dimensional score space of $g$, with a common penalty on the signed candidates (Appendix~\ref{app:projection}). Unlike ZSDC it allows the two positive contributions to coincide. It is also invariant to a common shift of the scores.

\begin{algorithm}[t]
\caption{One overwrite. The evaluator alone knows $s$.}
\label{alg:write}
\begin{algorithmic}[1]
\REQUIRE State $S$, key $k$, codebook $V$, rule, threshold $\tau$
\STATE $g\gets V^\top S^\top k$
\STATE Find $r_1,r_2,r_-$ in one scan of $g$
\STATE Output prediction $r_1$ before the write
\STATE $\erase\gets e_{r_1}$
\IF{rule is ZSDC and $g_2>\tau$ and $g_-<-\tau$}
  \STATE $\erase\gets e_{r_1}+e_{r_2}-e_{r_-}$
\ELSIF{rule is Proj}
  \STATE $p\gets g_2-g_- -2\tau$, $q\gets g_1-g_- -1-2\tau$
  \IF{$\max(p,q)>0$}
    \STATE $j\gets r_1$ if $q>p$, else $r_2$
    \STATE $\erase\gets e_{r_1}+e_j-e_{r_-}$
  \ENDIF
\ENDIF
\STATE Receive new label $s'$
\STATE $S\gets S+k(v_{s'}-V\erase)^\top$
\STATE \textbf{return} $S$
\end{algorithmic}
\end{algorithm}

\subsection{An accounting identity}\label{sec:account}

For analysis, assign coefficients $a_i=e_{y(i)}+m_i$ to key $i$, so $S=\sum_i k_i(Va_i)^\top$. Initialize every $m_i=0$. Grouping the error outer products of \citet{hu} by key gives the exact recursion
\begin{equation}\label{eq:res}
 m_i^+=m_i+e_s-\erase=a_i-\erase,\qquad
 m_j^+=m_j\quad(j\ne i).
\end{equation}
The new label cancels out of this equation. In particular $m_i^+$ is determined before drawing $s'$. We call a row clean if $m_i=0$. These coefficients are bookkeeping variables fixed by the update history. Recovering them from $S$ is unnecessary and the linear map to $S$ can have a kernel.

The three rules in \cref{alg:write} preserve integer residuals of sum zero. We call a unit difference $e_u-e_b$ a dipole. A row with negative mass
\[
 P(m)=\sum_r(-m_r)_+=\tfrac12\norm{m}_1
\]
is a sum of $P(m)$ dipoles. The last equality uses zero sum. For general $x$ we use only the definition by negative parts. If $m=e_u-e_b$ and $s,u,b$ are distinct, $a=e_s+e_u-e_b$. A signed rule that selects precisely these indices erases $a$ and leaves a clean row \emph{even when it predicted $u$}. A correct DD read of $s$ leaves $m$ unchanged. Thus prediction quality and progress toward repair can disagree in either direction.

\section{What a long-lived residual implies}\label{sec:waiting}

From now on each step selects a uniform key independently and replaces its label by a uniform draw from the other $d-1$ labels. A visit to a particular key means one of these edits to that key. Consider the first DD misread, with true label $u$ and predicted label $b$. After that update $m=e_u-e_b$. Let $G$ be the index of the first subsequent visit at which the old label is $b$, and $T$ the number of visits to the first return to $m=0$.

\begin{proposition}\label{prop:waiting}
Under \cref{eq:res}, every subsequent erasure rule with coordinatewise nonnegative coefficients, including real coefficients, satisfies $T\ge G$ on every path. At a natural first error, $G$ is geometric on $\{1,2,\ldots\}$ with mean $d-1$.
\end{proposition}
\begin{proof}
Before visit $G$, each increment of $m_b$ is $-\erase_b\le0$, so $m_b\le-1$. The write at the fault itself draws a fresh label excluding $u$, with chance $1/(d-1)$ of drawing $b$. Every miss leaves the same chance on the next draw.
\end{proof}

For an independently inserted dipole whose current label already excludes $b$, the first opportunity is delayed by one visit. Its mean waiting time is $d$. Proposition~\ref{prop:waiting} bounds the wait for exact repair ($m=0$). A nonnegative rule can split its subtraction across two positive peaks, leaving both at half strength and allowing fresh unit peaks to win while $m_b\le-1$ persists (Appendix~\ref{app:split}). The linear mistake lower bound for hard DD requires tracking the evolving background.

\paragraph{Why the background matters.}
Freeze the contribution $z$ of the other keys to $S^\top k_i$. Suppose the top index always belongs to the positive support of $a$, and two distinct positive peaks have unequal scores. With two such peaks the difference is
\begin{equation}\label{eq:order}
 g_s-g_u=\langle v_s-v_u,z-v_b\rangle .
\end{equation}
The cross terms in $\langle v_s-v_u,v_s+v_u\rangle$ cancel. Rank labels other than $b$ by increasing $\langle v_r,z-v_b\rangle$. DD keeps the \emph{lower} ranked label as its residual. Each wrong comparison sets a new minimum. The expected number of errors through repair is at most $1+H_{d-1}$, where $H_j$ is the $j$th harmonic number (Appendix~\ref{app:record}). A competitor that starts at the minimum can survive until $G$ and cause just one wrong answer. The linear lower bound below therefore needs the random evolution of the other rows.
\section{The cost of the first misread}\label{sec:main}

All keys and codewords are independent uniform draws on the unit sphere in $\R^d$, sampled once. Initial labels are independent and uniform on $[d]$. The edit stream is independent of the geometry. The analysis uses exact real arithmetic, natural logarithms, and
\begin{equation}\label{eq:scale}
 N=\left\lfloor\frac{d^2}{54\log d}\right\rfloor,\quad
 w=\lceil d^{1/8}\rceil,\quad R=\lfloor\exp(w/100)\rfloor .
\end{equation}
After global step $t$ let $D_t$ count nonzero residual rows and let $\err_t$ be the fraction of the $N$ keys with an incorrect top prediction. A query for this measurement does not edit the state.

\paragraph{Matched continuations.}
Let $B$ be the first step at which DD misreads the selected key before writing. On $F=\{B\le R/2\}$, complete that DD step, copy its state, and from then on run DD, ZSDC and Proj respectively on \emph{all} keys with the same future requests. The evaluator selects the faulted key $i_*$ and records the pre-write error indicator $I_{n,A}$ on its $n$th subsequent visit in branch $A$. Define
\begin{equation}\label{eq:window}
 Q_{d,A}=\sum_{n=1}^d I_{n,A},\quad
 U_A=\min(T_A,d),\quad J_A=\sum_{n=1}^{U_A}I_{n,A}.
\end{equation}
Here $B$ selects the key and $F$ selects the runs. $T_A$ counts visits to the first return of $m_{i_*}$ to zero, possibly infinite. $U_A$ caps this wait, $J_A$ counts errors through repair or the cap, and $Q_{d,A}$ includes later errors in the window. Thus $J_A\le\min(U_A,Q_{d,A})$, but $Q_{d,A}$ can exceed $U_A$. Only $Q_d$ needs no coefficients. All three are zero on $F^c$.

\begin{theorem}[Local cost under a common stability bound]\label{thm:main}
Fix $\tau\in[1/2,1)$ independently of $d$, and let $A$ be either signed rule at that threshold. Under \cref{eq:scale} the following hold as $d\to\infty$.
\begin{enumerate}
\item The fixed-window costs satisfy
\[
 \E Q_{d,\DD}=\Theta(d),\qquad \E Q_{d,A}=O_\tau(1).
\]
\item With probability at least $1-e^{-cw}$ for some $c>0$, simultaneously for every $0\le t\le R$,
\begin{equation}\label{eq:stable}
 D_t\le w,\quad \max_i P(m_i(t))\le8w^2,\quad
 \err_t\le2w/N.
\end{equation}
This holds jointly for the three rules started clean and both processes that switch from DD after $B$.
\item The stopped costs satisfy
\[
\begin{aligned}
 \E J_{\DD}&=\Theta(d),& \E U_{\DD}&=\Theta(d),\\
 \E J_A&\le\E U_A,& \E U_A&=O_\tau(1).
\end{aligned}
\]
\end{enumerate}
The cost bounds also hold conditionally on $F$. For $H=\lfloor d^{7.1}\rfloor$ and some $c'>0$,
\begin{equation}\label{eq:rare}
 \Pr(B\le d^5)=o(1),\quad \Pr(B>H)\le e^{-c'w}.
\end{equation}
\end{theorem}

Changing the convention on $F^c$ within $[0,d]$ changes each mean by at most $d\Pr(F^c)=o(1)$. Constants need not be uniform as $\tau$ approaches one.

\begin{corollary}[Separation on the same stream]\label{cor:joint}
There exist constants $\gamma,\eta>0$ and $K_\tau<\infty$ such that, for large $d$, conditionally on $F$ there is probability at least $\eta$ that \cref{eq:stable} holds throughout the horizon and
\[
 Q_{d,\DD}\ge\gamma d,\qquad
 \max(Q_{d,\zs},Q_{d,\proj})\le K_\tau .
\]
\end{corollary}
\begin{proof}
Choose $\gamma>0$ with $\E[Q_{d,\DD}/d\mid F]\ge2\gamma$. Since the ratio is bounded by one, the first inequality holds with conditional probability at least $\gamma$. The sum of the two signed costs has bounded conditional expectation. Choose $K_\tau$ large enough that its upper tail has probability at most $\gamma/4$ by Markov's inequality. Subtract the $o(1)$ conditional probability of violating \cref{eq:stable} and take $\eta=\gamma/2$.
\end{proof}

\begin{corollary}[First errors from initialization]\label{cor:own}
Under the assumptions of Theorem~\ref{thm:main}, run each rule from the same clean state on the same edits. Let $B_A$ be its first misread and $Q^{\rm own}_{d,A}$ its error count on the next $d$ visits to that key, set to zero if $B_A>R/2$. Exact-Diff uses the true old label only after prediction \citep{hu}. Then $B_{\rm Exact}=B$ pathwise and $\E Q^{\rm own}_{d,\rm Exact}=O(1)$.

For fixed $\tau\in[.62,1)$, with probability $1-o(1/d)$ both signed rules first err at $B$ and finish that edit in the DD state. Thus for either signed rule $A$,
$\E Q^{\rm own}_{d,A}=\E Q_{d,A}+o(1)=O_\tau(1)$, whereas $\E Q^{\rm own}_{d,\DD}=\Theta(d)$.
\end{corollary}
Appendix~\ref{app:own} bounds the probability of a signed correction on the clean trajectory through $B$, including the faulty write.

\subsection{Keeping the whole dictionary stable}\label{sec:global}

The argument has three parts. We first bound how many keys can be corrupted at once. We then follow the selected key to show why DD keeps making errors. Finally, we show how a signed rule clears the residual before many more errors occur.

To control the dictionary, separate ordinary interference from mistakes that have already been written back. Let $c_{ij}=k_i^\top k_j$ and define
\[
 Z_{ir}(t)=\sum_{j\ne i} c_{ij}\langle v_r,v_{y_t(j)}\rangle .
\]
If the largest off-diagonal absolute inner product within either family is $\kappa$, then for every history
\begin{equation}\label{eq:static}
 \norm{g_i-a_i-Z_i}_\infty
 \le \kappa\bigg(1+2P(m_i)+2\sum_{j\ne i}P(m_j)\bigg).
\end{equation}
Indeed, the local error is the off-diagonal part of $V^\top V$ acting on $a_i$, and every other residual has $\ell_1$ norm $2P(m_j)$. While the first two bounds in \cref{eq:stable} hold, the right side is $O(d^{-1/16})$ on the event $\kappa\le d^{-7/16}$. This is smaller even than the typical interference scale $\sigma=\sqrt{N}/d$ for large $d$.

\paragraph{Mass cannot grow on an ordinary visit.}
We reserve a small margin below the unit spacing of integer coefficients, calling a visit exceptional if the range of $Z_i(t)$ exceeds $.985$. At a nonexceptional visit before the first exit from the bounds, score differences deviate from coefficient differences by less than one. Distinct integer levels retain their order, even if all scores share a common offset. For all three rules this implies
\begin{equation}\label{eq:weak}
 P(m_i^+)\le P(a_i)=P(m_i)-\ind\{m_{i,s}<0\}.
\end{equation}
If $a_i$ has two or more positive coordinates, equality with the original mass preserves every negative coordinate. An arbitrary visit can add at most two units. The proof in Appendix~\ref{app:projection} treats a subtle case where the second ranked coordinate need not be positive.

\paragraph{Progress in pairs.}
Consider a row with $P>0$. Pick a negative coordinate $b$ before drawing the next label. Ask that the next old label avoid $b$ and the unique positive coordinate of $m$ if one exists. Ask that the following old label equal $b$. The conditional probability is at least $1/(2d)$. If both visits are ordinary, either the first reduces the mass or it preserves the negative coordinate and the second reduces it. This argument allows the identity of $b$ to change from pair to pair. It covers high thresholds that can decline to act even on accurately estimated coefficients.

\paragraph{Time and concurrency.}
We group edits into intervals long enough for every row to get many opportunities to remove a negative component. Counting label pairs before excluding visits with poor scores avoids conditioning on future noise. Two estimates are needed. For one row, a gap between observed blocks lets the labels mix, making repeated exceptional blocks unlikely. For many different rows the problem is that their errors share the same geometry, even when they occur at different times.

To handle the second dependence, remove the proposed exceptional rows from every background sum. The cost of removing a few terms is small by incoherence. Given the remaining keys and the true label stream, each removed key now faces a fixed test vector independently. The resulting product tail pays for the choice of rows, times and competing labels. Conditioning on the full key Gram matrix would lose this independence. Appendices~\ref{app:geom} and~\ref{app:blocks} give the counts and tail estimates.

These bounds close a first-exit argument. A row that is still nonzero must have experienced an exceptional visit in the current or preceding interval. A separate count at a fixed state controls exceptional rows even if they are never edited at that time. Combining both counts gives the dictionary bound. The proof accommodates a first misread and subsequent faults on other keys.

\subsection{From a selected fault to repeated DD errors}

The row and time of the first error depend on the entire preceding trajectory. We control the static process simultaneously at all rows up to a polynomial horizon that contains $B$ with high probability. Before $B$ the DD trajectory agrees exactly with this process. A union bound gives the early-time half of \cref{eq:rare}. For the other half we tilt a static score difference to exhibit a polynomially likely wrong ordering. Testing every row in separated blocks and controlling pairwise intersections gives a fault by $H$ with high probability (Appendix~\ref{app:first}).

Embed the edits in independent rate-one Poisson clocks, one per key. After the fault, the centered background at a fixed score coordinate retains a fraction $\rho=\exp(-d\Delta/(d-1))$ of its conditional mean over time $\Delta$. After a constant time $T_0$, the static scores on the target row have absolute value at most $0.49$ throughout the rest of the observation window, outside an event of probability $o(1/d)$ (Appendix~\ref{app:cool}). For the DD lower bound consider the positive-probability event of no target visit before $T_0$ and a first new label different from $b$.

Until label $b$ appears, the residual on a good path has form $e_{u_n}-e_b$ at visit $n$. The surviving index $u_{n+1}$ is either $u_n$ or the current label $s_n$. It depends on previous score comparisons. Assuming its background projection has the variance of an independent coordinate would ignore the selection effect in \cref{eq:order}.

Instead let $X_n$ be the centered static background evaluated at $u_n$. Switching to $s_n$ can increase the squared projection by at most the squared projection on that fresh label. For the centered coordinate $x_{n,r}$, this observation gives the pathwise bound
\[
 x_{n,u_{n+1}}^2\le x_{n,u_n}^2+x_{n,s_n}^2 .
\]
The second term uses the exogenous label and can be bounded without knowing who wins. The next random interval contracts the retained square by $\E\rho^2<1/3$. With a bounded initial bias $M_0$, Appendix~\ref{app:lower} proves
\[
 \E X_{n+1}^2\le\tfrac13\E X_n^2+9\sigma^2+M_0^2 3^{-n}.
\]
After $O(\log d)$ visits the selected projection is typically of order $\sigma$. For a constant fraction of the first $d$ opportunities in expectation, the negative coordinate is still present and both competing projections are moderate. A sufficiently long gap then has constant probability and leaves a fresh score difference with standard deviation at least $\sigma$. In particular the two competing labels alone have probability $2/d$ under a uniform refresh and give projections close to $+1$ and $-1$. Summing over background keys contributes variance of order $\sum_{j\ne i_*}c_{i_*j}^2/d$, even with the two competitors chosen from the history. A one-sided fourth-moment argument puts the true peak below its competitor with constant probability. Summing these witnesses yields $\E J_{\DD}=\Omega(d)$. We subtract the probability of leaving the good paths only after constructing the witnesses.

\subsection{Why a signed correction needs only a few visits}

A uniform half-unit error bound alone does not ensure that the signed rules fire. For example, $a=(1,1,-1)$ and $g=(0.7,0.7,-0.7)$ lead both rules back to DD at $\tau=0.75$. Requiring all $d$ scores to have error below $1-\tau$ would be too costly as $\tau$ increases.

Instead check the stronger bound only on $\supp(m)\cup\{s\}$. If $L$ target visits occurred by $T_0$, the mass is at most $1+2L$ and cannot increase thereafter on the good event. The set thus contains at most $3+4L$ coordinates. It is known at the start of each waiting interval. A constant-length gap makes the required errors small on this set with probability bounded away from zero for fixed $\tau$. Two such visits reduce every positive mass by at least one unit. The second visit allows distinct positive peaks to reappear if the first found them merged.

The resulting waiting bound applies to the whole window. Once a cooled row is clean, the half-unit margin makes the next read correct and excludes either signed trigger. The row stays clean through visit $d$. Pair trials can continue even after repair, so their count bounds both $U_A$ and $Q_{d,A}$ on the same event. The probability that the margin fails anywhere in the window is $o(1/d)$, so even charging all $d$ errors on those paths contributes $o(1)$. Appendix~\ref{app:upper} supplies the conditional trial argument.
\section{Experiments}\label{sec:experiments}

We use three protocols with synthetic keys: matched continuations from a shared DD fault, separate runs evaluated at each rule's own first error, and fixed-horizon survival from clean initialization. Unless specified, keys and codewords are independent normalized Gaussian draws, initial labels are uniform, and edits force a uniform label change.

\begin{table*}[t]
\caption{Mean errors in the next $d$ visits to the first key misread by DD, conditional on a fault by step $500N$. ZSDC and Proj ($\tau=.75$) start from the faulty DD write. Exact-Diff uses the true old label from the start, so it shares the first misread but avoids writing it back. The last column gives a paired reduction with a pointwise 95\% bootstrap interval.}

\label{tab:fork}
\centering
\begin{tabular}{rrcrrrrrc}
\toprule
$d$ & $N$ & Faults / runs & DD & ZSDC & Proj & Exact-Diff & DD$/d$ & DD minus ZSDC \\
\midrule
64  &37  &118/120&11.68&1.47&1.31&0.16&0.182&10.21 [8.93, 11.52]\\
128 &129 &120/120&24.43&0.68&0.53&0.04&0.191&23.76 [21.29, 26.23]\\
192 &269 &120/120&37.35&0.51&0.33&0.01&0.195&36.84 [33.02, 40.73]\\
256 &454 &117/120&54.63&0.47&0.31&0.02&0.213&54.16 [48.44, 59.64]\\
\bottomrule
\end{tabular}
\end{table*}

\begin{figure*}[t]
\centering
\includegraphics[width=.96\textwidth]{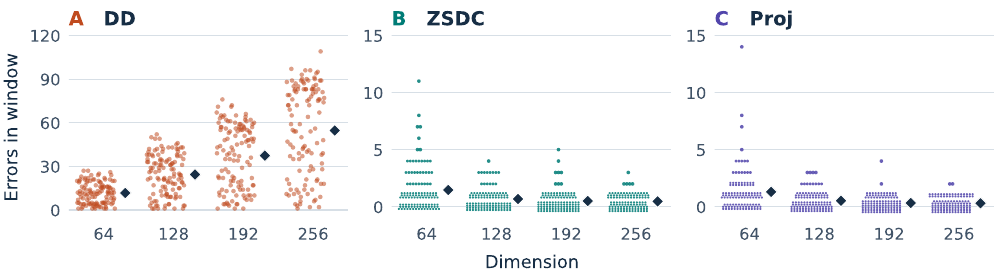}
\caption{Errors $Q_d$ in the trials of \cref{tab:fork}. Each dot represents one trial. Diamonds mark means. In B and C, dots with equal counts are stacked around the integer value. Panel A uses a wider vertical range.}
\label{fig:paired}
\end{figure*}

\subsection{Equal windows after a natural misread}

For $d=64,128,192,256$, \cref{eq:scale} gives $N=18,62,129,218$ keys. We tested these loads directly (Appendix~\ref{app:bridge}). To observe more faults we also used $N=\lfloor d^2/(26\log d)\rfloor$, roughly doubling the key count. Table~\ref{tab:fork} reports this higher load. Of 480 trials, 475 had a DD fault within budget. We exclude the other five from conditional means and continue every triggered stream through $d$ more visits, including all intervening edits.

\paragraph{Reading versus writing an error.}
At $d=128$, DD made $24.43$ further errors on average and Exact-Diff made $0.04$. Both faced the same first interference pattern. Exact-Diff removed the correct association on that step and on every later write. The difference measures the cost of using predicted old labels over the trajectory.

\paragraph{No switch.}
At $d=128$, starting each rule clean, ZSDC and Proj first erred on the same step as DD in 111 and 87 of 120 trials. In 103 and 66 trials, respectively, no correction fired through that step. Their mean counts on their own first-error keys were $0.65$ and $0.38$. Appendix~\ref{app:ownruns} reports waiting times and censoring. The same-state comparison isolates repair, while the second protocol includes early interventions.

\paragraph{Can a nonnegative rule also suppress errors?}
Yes. On the same 128-dimensional windows, softmax at inverse temperature $\beta=8$ was competitive with ZSDC (\cref{tab:stress}). Yet only $\beta=16$ among four tested settings had survivors in the separate stress test. Increasing $\beta$ reduces the mass removed from unrelated labels on clean reads, but also concentrates subtraction on the stronger of two competing peaks. Appendix~\ref{app:gridres} quantifies both effects.

\paragraph{Isolating refresh.}
We also tested $N>d$ at the load in \cref{eq:scale} by injecting one error and maintaining the other rows with true old labels. At $d=768$, $N=1{,}644$, DD made $5.73$ errors with frozen interference and $164.87$ when other keys changed. This intervention tests the mechanism of \cref{eq:order} separately from natural fault selection (Appendix~\ref{app:over}).

\paragraph{How much depends on the stopping rule?}
Stopping at the first return to $m_{i_*}=0$ can favor a rule that clears its residual early but errs again. Table~\ref{tab:fork} and Figure~\ref{fig:paired} therefore report $Q_d$ over all $d$ subsequent visits. The replay also reproduced the original stopped counts $J$, capped repair times $U$, and recovery indicators on every trial (Appendix~\ref{app:data}).

At $d=64$, extending the window changes the ZSDC mean from $0.81$ to $1.47$ and the projection mean from $0.64$ to $1.31$. After a first repair, 25 of 118 keys were misread again by ZSDC and 37 by Proj. At $d=256$ these counts were 2 and 3 out of 117. At this dimension the median $Q_d$ was 59 for DD and zero for both signed methods.

The coefficient waiting bound is directly testable. All 475 DD runs satisfied $U\ge\min(G,d)$, with strict inequality in 23. At $d=128$ the mean DD residence time was $83.07$ visits, near the geometric lower bound of $80.83$, while its mean error count was $24.43$. Waiting explains the duration of exposure. It leaves open how often the exposed row gives the wrong answer.

\paragraph{Local versus dictionary error.}
For \cref{fig:intro}, we additionally recomputed all 129 predictions immediately before each target visit in the 128-dimensional runs. Each method saw $120\cdot128$ such snapshots. Summing the DD error fractions through visit 128 gave $0.50$ errors per key on average, versus $24.43$ for the selected key. For ZSDC the corresponding per-visit error rates were $0.027\%$ and $0.527\%$, and for projection $0.028\%$ and $0.410\%$.

\subsection{Running each rule from the start}\label{sec:fromstart}

We test stability from clean initialization at $d=128$ with $C=256$ labels and $N=288$ keys across 30 shared seeds. A run survives if dictionary accuracy stays at or above $90\%$ at initialization and after every epoch through epoch 500. Each epoch comprises 288 edits sampled with replacement. We continue failed runs to the endpoint and include them in the accuracy average.

\begin{table}[t]
\centering
\caption{At $d=128$, $Q$ averages the 120 matched windows ($N=129$) in Table~\ref{tab:fork}. Only Exact-Diff prevents the faulty write. Other columns use 30 clean starts ($N=288$, $C=256$). We give survival counts, exact 95\% intervals, epoch-500 accuracy and the fraction of clean edits firing a signed branch. The last three columns are percentages. Dashes denote inapplicable entries.}
\label{tab:stress}
\small
\setlength{\tabcolsep}{3pt}
\begin{tabular}{@{}lrrrrr@{}}
\toprule
Rule & $Q$ & Surv. & 95\% interval & Acc. & Fire\\
\midrule
Exact-Diff & .04 &30&[88.43, 100]&99.59&---\\
DD &24.43&0&[0, 11.57]&53.55&---\\
Delta $\eta=.5$ &10.81&0&[0, 11.57]&70.17&---\\
Delta $\eta=1$ &19.10&0&[0, 11.57]&52.52&---\\
Softmax $8$ &.86&0&[0, 11.57]&90.09&---\\
Softmax $16$ &1.94&29&[82.78, 99.92]&96.04&---\\
Softmax $32$ &4.23&0&[0, 11.57]&80.02&---\\
Softmax $64$ &7.03&0&[0, 11.57]&66.91&---\\
\midrule
ZSDC .50 &2.69&0&[0, 11.57]&42.78&49.258\\
Proj .50 &9.28&0&[0, 11.57]&42.82&71.775\\
ZSDC .75 &.68&30&[88.43, 100]&98.65&0.145\\
Proj .75 &.53&29&[82.78, 99.92]&97.19&0.588\\
ZSDC .80 &.86&24&[61.43, 92.29]&90.82&0.040\\
Proj .80 &.56&30&[88.43, 100]&98.98&0.151\\
\bottomrule
\end{tabular}
\end{table}

\paragraph{A correction can start a fault.}
Any signed trigger on a clean row leaves a residual. At $\tau=.50$, both gates fired often and finished below DD (Table~\ref{tab:stress}). Raising the threshold can also miss repairs: on clean snapshots with and without an injected residual, moving ZSDC from $.75$ to $.80$ cut false triggers from $.131\%$ to $.031\%$ and exact repairs from $70.12\%$ to $59.87\%$ (Appendix~\ref{app:cf}).

\paragraph{Holding scores fixed.}
Clean visits under different algorithms need not have the same distribution. We took each clean score vector along the ZSDC $0.75$ trajectories and evaluated all three candidate tests without writing back their counterfactual decisions. ZSDC $0.75$ fired on $0.145\%$ of these vectors. Proj fired on $0.634\%$ at $0.75$ and $0.165\%$ at $0.80$. The direction at equal thresholds follows from $g_2>\tau$ and $g_-<-\tau$ implying $g_2-g_->2\tau$. The size of the difference depends on the visited states.

At $0.75$ the two rules disagreed on survival for only one seed. At $0.80$ all six discordant pairs favored projection. The latter comparison has two-sided exact $p=0.03125$ before correction and $0.09375$ after Holm correction over three exploratory comparisons (Appendix~\ref{app:data}). Neither survival difference was significant after Holm adjustment.

\begin{table}[t]
\caption{Changing the correction under the same gate. Same 30 seeds as Table~\ref{tab:stress}. Accuracy averages epochs 451--500. Gate is the percentage of all edits that triggered a correction. Accuracy is in percent.}
\label{tab:ablate}
\centering\small
\begin{tabular}{@{}llrr@{}}
\toprule
Rule & Added to DD & Accuracy & Gate\\
\midrule
DD & $0$ &54.34&---\\
Add only & $v_{r_-}$ &57.87&23.81\\
Subtract mean & $v_{r_-}-\bar v$ &58.37&23.31\\
Random pair & $v_{r_-}-v_j$ &35.51&77.24\\
ZSDC & $v_{r_-}-v_{r_2}$ &98.75&1.00\\
\bottomrule
\end{tabular}
\end{table}

\paragraph{Which component should be subtracted?}
We held the ZSDC gate at $0.75$ and varied the correction to the DD write vector (\cref{tab:ablate}). Subtracting the codebook mean $\bar v$ or a random codeword $v_j$ with $j\ne r_-$ preserves the coefficient sum. Both controls averaged below $60\%$ accuracy.

Subtracting the runner-up instead gave $98.75\%$ with the same gate. As the trajectories diverged, the gate fired more often under both controls. Preserving the coefficient sum alone did not sustain high dictionary accuracy (Appendix~\ref{app:controls}).

\subsection{Sensitivity to the evaluation protocol}

Under uniform access, 29 of 30 ZSDC runs in a separate cohort survived 500 epochs but only 22 survived 2,000. With inverse-rank requests, 5 survived 500 epochs, compared with 0 for DD and 18 for Proj. ZSDC averaged $64.34\%$ over keys but $82.12\%$ on incoming requests during the last 50 epochs. Adding a two-sided repeated-peak branch to ZSDC gave only 6 survivors (Appendices~\ref{app:traffic} and~\ref{app:gridres}).

On a 64-center digit codebook, even whitening failed to sustain the single-checkpoint criterion for 2,000 epochs (Appendix~\ref{app:sensitive}). With 256 normalized BERT embeddings \citep{turc2019}, no run survived with raw or centered vectors. Whitening raised initial accuracy from $93.65\%$ to $99.84\%$. DD still finished at $60.49\%$, while ZSDC and Proj retained $98.94\%$ and $98.88\%$. On two further whitened subsets both signed rules again had 30 survivors and DD had none (Appendices~\ref{app:bert} and~\ref{app:subsets}).

\section{Scope and limitations}\label{sec:limits}

The theorem separates the frequency of a first error from its consequences in a discrete codebook memory. Measuring from the onset of a fault avoids oversampling longer episodes. The analysis assumes independent spherical geometry, uniform forced changes and exact arithmetic. The embedding tests vary the codebook while keeping keys and requests synthetic. They cannot predict performance in trained sequence models.

At all four dimensions tested at the load in \cref{eq:scale}, the theoretical horizon $R$ rounds down to one edit and $N<d$. Although independent keys then admit exact dual read vectors almost surely, every rule queries with the raw keys $k_i$, as in the asymptotic regime $N/d\to\infty$ where no left inverse exists. At $d=128$ and $N=62$, 20 of 120 trials produced a DD fault within $3{,}000N$ edits. On those trials, DD, ZSDC, Proj and Exact-Diff averaged $20.15$, $.55$, $.40$ and $.05$ subsequent errors. At $d=192,256$, we observed a single fault across all $500N$-edit trials. The empirical scaling exponent and the sharp capacity constant remain open, with $1/54$ a sufficient value.

With $N>d$, rank and trace give $\kappa^2\ge(N-d)/(d(N-1))$. If $D_t\gg\sqrt d$ at the asymptotic load, the right side of \cref{eq:static} diverges even when few keys are affected in relative terms. Extending the stability bound requires controlling cancellations between residuals and the same inner products that influence their signs.
\section*{Impact Statement}
A system that checks only average recall can miss repeated errors on one record. Our evaluation requires a trusted history of labels, which may itself be sensitive in applications. The experiments use simulated edit streams and codebooks derived from public digit images and pretrained word embeddings. The bounds concern a mathematical memory model. They provide no guarantee of record deletion, privacy, or correctness for a deployed system.
\section*{AI Disclosure Statement}
ChatGPT was used to improve readability and to assist with simulation code development and the typesetting of mathematical equations. The author verified the derivations and experimental results.

\clearpage
\appendix
\onecolumn
\section{Erasure algebra and fixed backgrounds}\label{app:projection}

We prove \cref{thm:main} in stages. This section is deterministic apart from the order of the fresh labels in the last subsection. Appendices~\ref{app:geom} and \ref{app:blocks} give a common event for the five trajectories. Appendices~\ref{app:first}--\ref{app:upper} analyze the selected fault on the original probability space. All constants in the probability estimates below are independent of $d$ unless an explicit dependence is given. The letter $c$ may denote different positive constants.

\subsection{Projection and conservation}

Consider the candidates $e_j$, $e_j+e_\ell-e_b$ with distinct indices, and $2e_j-e_b$ with $j\ne b$. Within each class the squared norm is constant. Maximizing the inner product with $g$ puts the negative entry at the bottom and the positive entries at the top, giving $h_0,h_1,h_2$. Relative to $h_0$ the squared distances to $g$ differ by
\[
 0,\qquad 2-2(g_2-g_-),\qquad 4-2(g_1-g_-).
\]
Adding $4\tau-2$ to each of the latter two and multiplying by $-1/2$ gives \cref{eq:profit}. This is a projection in coefficient-score coordinates. A projection of $S^\top k_i$ onto value vectors $Vh$ would involve the Gram matrix $V^\top V$ in the quadratic term.

The sum of a residual changes by $1-\ind^\top\erase$ at each visit. In particular, an attempted correction that only adds back the lowest codeword, $\erase=e_{r_1}-e_{r_-}$, raises the sum by one. If every later step has erasure sum at most one, the row cannot return to zero. This argument concerns the coefficient representation induced by the path. Indeed with $K=[k_1,\ldots,k_N]$ and $M$ having rows $m_i^\top$, the physical error is $KMV^\top$. A small physical error alone gives no dimension-free control of $P$ in poorly conditioned directions. A real null space need not contain nonzero integer vectors.

\subsection{A comparison lemma}

\begin{lemma}\label{lem:weak}
Let $d\ge3$ and $\tau\in[1/2,1)$ for the signed rules. Write $a=m+e_s$, where $m$ is an integer vector of sum zero. If
\begin{equation}\label{eq:pairmargin}
 \max_{r,q}|(g_r-g_q)-(a_r-a_q)|<1,
\end{equation}
each rule satisfies \cref{eq:weak}. When $a$ has at least two positive entries and $P(m^+)=P(m)$, the negative parts of $m^+$ and $m$ agree coordinatewise. In all cases, even without \cref{eq:pairmargin}, $P(m^+)\le P(m)+2$.
\end{lemma}
\begin{proof}
For general $x$, $P(x)=(\norm{x}_1-\ind^\top x)/2$. Adding $e_s$ reduces $P$ by one if $m_s<0$ and preserves it otherwise. The ordering of unequal integer coefficients is strict under \cref{eq:pairmargin}. The largest coefficient is positive since $\ind^\top a=1$. If $P(a)=0$, $a$ is a coordinate vector and $g_2-g_-<1$, $g_1-g_-<2$. These exclude both signed branches including at $\tau=1/2$. The update leaves zero residual.

If $P(a)>0$ the minimum is negative. Erasing just the maximum leaves $P(a)$ unchanged. If two coefficients are positive then $h_1$ subtracts one from each of two positive entries and adds one to a negative entry, reducing $P(a)$ by one. A winning $h_2$ requires $g_1-g_2\ge1$, hence $a_{r_1}\ge a_{r_2}+1\ge2$, and also reduces $P(a)$ by one. Thus equality with $P(m)$ in the two-positive case requires $m_s\ge0$ and a single subtraction, preserving the negative part.

If only one coefficient is positive it is at least two. Using $h_2$ still reduces $P(a)$ by one. Using $h_1$ may subtract from a nonpositive coordinate, but adding to the negative minimum offsets that cost. For instance $a=(4,-1,-2)$, $g=(4.8,0.6,-0.8)$, $\tau=0.55$ has maximum difference error $0.8$. ZSDC leaves $(3,-2,-1)$, with negative mass still three. Finally the negative mass of any increment $e_s-\erase$ is at most two. Subadditivity gives the unconditional bound.
\end{proof}

\subsection{A record process with fixed interference}\label{app:record}

Assume the ordering and support conditions of \cref{sec:waiting}. At any comparison before the first hit of $b$, DD subtracts the higher scoring positive peak. If the true and surviving labels coincide, the coefficient is two and a single copy remains. Otherwise \cref{eq:order} shows that the retained label has the smaller rank. In particular the label left by the preceding comparison has rank at most that of the preceding true label. The forced exclusion of that true label on the next draw therefore excludes neither $b$ nor any strict improvement. This also holds for the first draw after the fault since the excluded label is then the initial survivor $u$.

Let $f_k$ count expected future errors through repair starting just before a draw with surviving rank $k$. Ignore draws until one of the $k-1$ lower ranks or $b$ occurs. Each eligible outcome is equally likely at this first hit, since all remain available at every ignored draw. A lower rank causes one error and replaces the survivor. Hitting $b$ leaves only the survivor in $a$, so that visit gives one error and repairs the row. Thus
\[
 f_k=1+\frac1k\sum_{j<k}f_j,\qquad f_1=1,\qquad f_k=H_k .
\]
An arbitrary prescribed first comparison before the random draws adds at most one error. These conclusions describe a fixed ordering for which the assumptions hold throughout, not conditioning a dynamic trajectory on a future support event. Such a setting exists, for example with an orthonormal codebook and distinct fixed background scores of absolute value below $1/4$.
\section{Static interference over a growing time horizon}\label{app:geom}

Throughout, $c_{ij}=k_i^\top k_j$, $\bar v=d^{-1}\sum_\ell v_\ell$, $\sigma^2=N/d^2$, and $\kappa$ is the maximum absolute off-diagonal inner product within either the key family or the codebook. For $r\ne q$ put $h_{rq}=v_r-v_q$. An exceptional pair $(i,t)$ satisfies $\max_{r,q}|Z_{ir}(t)-Z_{iq}(t)|>0.985$. An exceptional visit at step $u$ means that $(i_u,u-1)$ is exceptional. Both definitions involve only true labels and geometry.

\subsection{Geometry}\label{app:typical}

If $U$ is uniform on the unit sphere, then for any $x$ and real $\lambda$,
\begin{equation}\label{eq:sph}
 \E e^{\lambda U^\top x}\le \exp(\lambda^2\norm{x}^2/(2d)).
\end{equation}
Indeed, odd moments vanish. Writing a standard Gaussian as its independent length times its direction gives the $2m$th moment in a unit direction as $(2m-1)!!/[d(d+2)\cdots(d+2m-2)]$. Termwise comparison proves the bound. For $X=\sum_j b_j U_j$ with independent such directions and deterministic weights of squared sum $q>0$, integrate \cref{eq:sph} against an independent standard Gaussian $G$ to obtain
\[
 \E e^{t\norm X^2}=\E e^{\sqrt{2t}G^\top X}
 \le(1-2tq/d)^{-d/2}\quad(0<t<d/(2q)).
\]
Optimizing the exponential bound at $2tq/d=\xi/(1+\xi)$ gives
\begin{equation}\label{eq:norm}
 \Pr\{\norm X^2>(1+\xi)q\}\le
 \exp[-d(\xi-\log(1+\xi))/2],\qquad \xi>0 .
\end{equation}
For zero weights the upper-tail event is empty.

With failure probability at most $e^{-\Omega(w)}$, the following event $\mathcal T$ holds simultaneously over the indicated indices:
\begin{align}
 \kappa&\le d^{-7/16},&
 .99N/d\le\sum_{j\ne i}c_{ij}^2&\le1.01N/d,&
 \left|\sum_{j\ne i}c_{ij}\right|&\le d^{9/16},\notag\\
 |\langle v_r,\bar v\rangle|&\le d^{-7/8},&
 \sum_\ell\langle v_r,v_\ell\rangle^2&\le2.01,&
 \sum_\ell\langle h_{rq},v_\ell\rangle^2&\le4.04.\label{eq:typ}
\end{align}
To see this, condition on the common column in any row of inner products. The first and third inequalities follow from \cref{eq:sph} with exponents of order at least $d^{1/8}$ and $d^{1+9/8}/N$, respectively. In the codebook mean the deterministic diagonal contributes $1/d$, and the remainder has sub-Gaussian variance proxy $(d-1)/d^3$. For sums of squares, $Y=d(U^\top x)^2$ for a unit direction has mean one and tail at most $2e^{-t/2}$ at $t$. The bound $e^u\le1+u+u^2e^{|u|}/2$ gives $\E e^{\lambda(Y-1)}\le e^{C\lambda^2}$ for sufficiently small $|\lambda|$, uniformly in $d$. A fixed relative deviation of an average of $n$ independent such terms has probability $e^{-\Omega(n)}$. The single codeword sum includes one diagonal term. For the last sum condition on its two endpoints. They contribute $2(1-\langle v_r,v_q\rangle)^2=2+o(1)$ on the coherence event. The remaining sum has conditional mean $(d-2)\norm{h_{rq}}^2/d=2+o(1)$ there. Apply the square bound to the remaining independent directions before imposing any restrictions on them. Polynomially many unions preserve the stated probability.

\subsection{A single visit and separated blocks}\label{app:mix}

Partition time into blocks of $Nw$ steps and intervals of $128dw$ consecutive blocks, all aligned at the start of the process. Extend the stream past $R$ through its last interval and one further complete interval. The number of steps is at most $\exp(w/100+O(\log d))$. Each row gets between $w/2$ and $2w$ visits in every block except on an event of probability at most $2e^{-w/8}$ per row and block, by binomial tails. A union bound leaves failure $e^{-\Omega(w)}$. Fix any such schedule of keys. It is independent of the geometry and label draws.

At every fixed state the true labels are independent uniform variables conditional on this schedule. This follows from independence of row transitions and preservation of the uniform law. For fixed geometry in $\mathcal T$ the absolute mean of $Z_{ir}$ is at most $d^{9/16-7/8}=d^{-5/16}$. For a difference, its absolute mean is at most twice this. Its centered summands are independent, bounded in magnitude by $4d^{-7/16}$, with variance sum at most
\[
 (1.01N/d)(4.04/d)=4.0804\sigma^2 .
\]
We use Bernstein's inequality in the form $2\exp[-t^2/(2(v+bt/3))]$ for two tails with variance sum $v$ and summand bound $b$. The exponent at $t=.985-2d^{-5/16}$, divided by $\log d$, tends to at least $.985^2\cdot54/(2\cdot4.0804)>6.3$. Hence for large $d$
\begin{equation}\label{eq:tail}
 \Pr(|Z_{ir}-Z_{iq}|>.985\mid K,V,\text{schedule})\le d^{-6.3}.
\end{equation}
For one coordinate the variance sum is at most $2.04\sigma^2$ and the summand bound is $2d^{-7/16}$. The same calculation at $.49$ gives $d^{-3.15}$.

Only the row being edited is checked at each visit. Starting in stationarity the probability of any exceptional visit in a block is at most $Nwd^2d^{-6.3}\le d^{-2.17}$. To iterate, the label transition matrix has eigenvalue $-1/(d-1)$ on the zero-sum subspace and preserves constants. From any starting configuration, after an intervening unobserved block the joint label law is within $N(d-1)^{-w/2}$ in total variation of product uniform, by the row bounds and a product coupling. For any $k$ specified blocks of the same parity, reveal only these blocks successively. The probability they all contain an exceptional visit is at most $(2d^{-2.17})^k$. The skipped blocks are averaged out. If more than $w$ blocks in one interval contain exceptional visits, at least $k=\lfloor w/2\rfloor$ of one parity do. The union over intervals and choices costs at most
\[
 2\exp(w/100+O(\log d))(128dw)^k(2d^{-2.17})^k
 =e^{-\Omega(w\log d)} .
\]
Thus each row has at most $2w^2$ exceptional visits per interval.

\subsection{Different rows at different times}\label{app:delete}

A single exceptional block might involve many rows. We return to the randomness of the keys, keeping the schedule fixed. Specify a set $I$ of $w$ rows and a time $t_i$ and ordered pair $r_i,q_i$ for each. Set
\[
 X_i=\sum_{j\notin I}k_j b_{ij},\qquad b_{ij}=\langle h_{r_iq_i},v_{y_{t_i}(j)}\rangle .
\]
Given a codebook satisfying its part of \cref{eq:typ}, $\sum_{j\notin I} b_{ij}^2$ is a sum of independent terms in $[0,4]$ for each fixed $i$, of total mean at most $4.04N/d$. Its variance is at most four times its mean. Bernstein gives an upper bound $4.07N/d$ outside probability $e^{-\Omega(N/d)}$. Conditional on the labels and codebook, \cref{eq:norm} with $1+\xi=4.10/4.07$ now controls $\norm{X_i}^2$ by $4.10N/d$ except on a further event of probability $e^{-\Omega(d)}$. A union over $i$ suffices. No independence between the $t_i$ is used.

On $\mathcal T$ an exceptional difference at the specified pair implies $|k_i^\top X_i|>.985-2w d^{-7/16}$. Use this inclusion to drop the coherence restriction before conditioning on $V$, the entire true label stream, and $(k_j)_{j\notin I}$. The $X_i$ are now fixed and $(k_i)_{i\in I}$ are still independent uniform directions. If all vector bounds hold, each conditional tail is at most
\[
 2\exp\left[-\frac{(.985-2wd^{-7/16})^2d^2}{2\cdot4.10N}\right]\le d^{-6.3}.
\]
The limiting exponent coefficient is greater than $6.38$. Thus for one specified tuple $\nu$ of witnesses the probability of $\mathcal T\cap E_\nu$ is at most $d^{-6.3w}+w(e^{-cN/d}+e^{-cd})$, where $E_\nu$ means all specified differences exceed the cutoff in absolute value.

In two neighboring intervals a row is visited at most $512dw^2$ times. The schedule determines all candidate times. The counts for visits in such an interval pair and for all rows at one common state, respectively, are bounded by
\[
 \binom Nw(512dw^2d^2)^w\le d^{(5.125+o(1))w},
 \qquad \binom Nw d^{2w}\le d^{(3.875+o(1))w}.
\]
Use $\Pr(\bigcup_\nu E_\nu)\le\Pr(\mathcal T^c)+\sum_\nu\Pr(\mathcal T\cap E_\nu)$. Since $N/d\gg w\log d$, we can union over every interval pair and every state, counting the geometry exception only once. With failure $e^{-\Omega(w)}$, fewer than $w$ distinct rows have exceptional visits in each neighboring pair, and fewer than $w$ rows are exceptional at each state. These two conclusions serve different purposes.

\section{A common stability proof}\label{app:blocks}

Fix the key schedule satisfying the visit counts. For each process, row and interval, skip the first visit to that row and pair the rest consecutively, discarding a possible final singleton. There are at least $32dw^2-1$ pairs. We use the first $32dw^2-1$. Just before drawing the new label at the visit \emph{preceding} each pair, the next residual is known by \cref{eq:res}. It cannot change before the pair begins. This is true also when the preceding update is the first DD error. Each erasure is determined before its fresh label draw.

If $P>0$ choose a negative coordinate $b$ measurably, for example the least such index. Ask that the first old label avoid $b$ and, if there is a unique positive coordinate of $m$, also avoid that coordinate. Ask that the second old label equal $b$. For $P=0$ choose an arbitrary $b$ and omit the second exclusion. Given this history the probability of an opportunity is at least
\[
 (1-2/(d-1))/(d-1)\ge1/(2d)
\]
for sufficiently large $d$. The two draws used by consecutive pairs do not overlap. The indicator of each opportunity is known by the next preparation time. For indicators with these conditional lower bounds, iterating $\E[e^{-\lambda I}\mid\F]\le1-(1-e^{-\lambda})/(2d)$ for $\lambda>0$ gives the binomial lower-tail bound. The comparison mean is $16w^2-O(1/d)$. The probability of fewer than $10w^2$ opportunities is $e^{-\Omega(w^2)}$. This construction does not assume any score event. A union over all rows, intervals and five processes costs $e^{w/100+O(\log d)}$ times a constant.

Now intersect with the events in Appendix~\ref{app:geom}. Until and including the update that first violates a mass or row-count bound, \cref{eq:static} applied to the preceding state gives pairwise perturbation beyond $Z$ at most
\[
 2d^{-7/16}(1+16w^2+16w^3)=O(d^{-1/16})<.015 .
\]
Thus every nonexceptional visit up to that update satisfies \cref{eq:pairmargin}. On an opportunity with both visits nonexceptional, a zero mass stays zero. For positive mass, if the first old label has negative residual, Lemma~\ref{lem:weak} gives a decrease. Otherwise $a$ has at least two positive coordinates by the exclusions. Either mass falls or $b$ stays negative and the second visit reduces mass. No operation on another row changes this accounting.

In a full interval at most $2w^2$ pairs are spoiled by exceptional visits. There remain at least $8w^2$ services, each acting no worse than $x\mapsto(x-1)_+$ on mass. All positive increments together are at most $4w^2$, including unpaired visits. Moving an increment after a service can only increase an upper bound since $(x+a-1)_+\le(x-1)_++a$ for $a\ge0$. For $h$ services and total arrivals $a$, final mass is at most $(P_{\rm start}-h)_++a$. Starting from at most $4w^2$ gives at most $4w^2$ at the end and $8w^2$ anywhere in the interval, including an incomplete prefix. A complete interval without an exceptional visit to that row clears it.

Consequently any row still nonzero must have had an exceptional visit in the current or previous interval. For the first interval use clean initialization. The neighboring-interval count precludes a first violation of $D_t\le w$, while the preceding mass bound precludes the other possible violation. Finally every clean row that is nonexceptional at a fixed state predicts correctly by \cref{eq:pairmargin}. Add the two counts of at most $w$ to obtain \cref{eq:stable}. Only a forward extension of the edit stream was used. This proves part 2 of \cref{thm:main}.
\section{Locating the first error}\label{app:first}

First consider a DD process with no switch. Up to its first prediction error its coefficients are exactly the true one-hot labels. On $\mathcal T$ a mistake at that time requires a competitor to overcome a clean score gap $1-\langle v_r,v_s\rangle>.985$ by the static difference. Cover the first error by a union of static events at the scheduled visits. Conditioning only on the key schedule, the geometry, and the true label of that visit preserves the product uniform law on the other labels. Equation~\eqref{eq:tail} therefore gives
\begin{equation}\label{eq:short}
 \Pr(B\le h)\le e^{-\Omega(w)}+h(d-1)d^{-6.3}.
\end{equation}
There is no conditioning on the absence of earlier mistakes. At $h=d^5$ the second term is $O(d^{-0.3})$.

\subsection{An upper tail for the first error}\label{app:fast}

Set $H=\lfloor d^{7.1}\rfloor$. To compare the first errors of different rules we need the DD error to occur before a spurious signed correction becomes likely. Testing one designated row in each block loses a factor of $N$. Instead, in every even block through $H$ we test the first visit to \emph{each} row. The test times are fixed given a schedule satisfying Appendix~\ref{app:mix}. We first work within one such block started with independent uniform labels. All tests use the clean sum of the current true associations, regardless of past predictions.

\paragraph{Uniform geometry for the tests.}
We refine $\mathcal T$ at additional cost $e^{-\Omega(w)}$. Uniformly over rows and over $r\ne q$ we require
\[
 \sum_{j\ne i} c_{ij}^2=(1+o(1))N/d,\qquad
 \sum_\ell\langle h_{rq},v_\ell-\bar v\rangle^2=4+o(1).
\]
Take relative tolerance $d^{-1/8}$ in the square concentration proof in Appendix~\ref{app:typical}. Optimizing the small-parameter moment bound there gives failure $2\exp[-\Omega(n d^{-1/4})]$ for $n$ independent directions. The two endpoint terms contribute $2+o(1)$ and centering subtracts $d\langle h_{rq},\bar v\rangle^2=o(1)$.

For the tests at two different rows $i,k$ of a block, let $n_j$ count changes to row $j$ between the two pre-edit states and put $\lambda_j=(-1/(d-1))^{n_j}$. We also require
\[
 \left|\sum_{j\notin\{i,k\}}\lambda_j c_{ij}c_{kj}\right|=o(N/d)
\]
uniformly over these pairs and blocks. Indeed, condition on $k_i,k_k$ and the schedule. The independent terms $d c_{ij}c_{kj}$ have mean $c_{ik}$ and uniformly exponential tails by $2|xy|\le x^2+y^2$ and \cref{eq:sph}. The same centered moment argument, valid with the fixed weights $|\lambda_j|\le1$, bounds deviations above $Nd^{-1/8}$ in the scaled sum by $2\exp[-\Omega(Nd^{-1/4})]$. The scaled mean is at most $N\kappa$ in magnitude on $\mathcal T$. We impose the coherence restriction after bounding deviations. There are only polynomially many tests to consider.

\paragraph{One witness.}
If the true label at row $i$ is $s$, test competitor $r=1+(s\bmod d)$. Conditional on $s$, the centered part of its clean advantage has the law of
\[
 X=\sum_{j\ne i}c_{ij}\langle h_{rs},v_{y(j)}-\bar v\rangle,
 \qquad v_X=\var X=(4+o(1))\sigma^2 .
\]
All bounds here are uniform in $s$. Fix $\delta=.001$. The event $E_i=\{1+\delta\le X\le1+3\delta\}$ implies a strict clean misread, since the score gap to overcome is $1+o(1)$. Write $\psi(t)=\log\E e^{tX}$ and $\lambda=(1+2\delta)/v_X$. For $0\le t\le\lambda=O(\log d)$, tilting by $e^{tX-\psi(t)}$ preserves independence. Each marginal density ratio is between $e^{-8\lambda\kappa}$ and $e^{8\lambda\kappa}$. By the variational characterization of variance as the minimum expected squared distance from a constant, $\psi''(t)=(1+o(1))v_X$ uniformly. Integration gives $\psi'(\lambda)=1+2\delta+o(1)$ and $\psi(\lambda)=(1+o(1))\lambda^2v_X/2$. Under the tilted law $E_i$ has probability at least $1/2$ by Chebyshev's inequality. Therefore
\[
 \Pr(E_i\mid s)\ge\tfrac12\exp\{\psi(\lambda)-\lambda(1+3\delta)\}\ge d^{-6.8}.
\]
Indeed the limiting exponent is $(54/4)[(1+2\delta)(1+3\delta)-(1+2\delta)^2/2]<6.8$. Averaging over $s$ costs no power of $d$.

\paragraph{Two witnesses.}
Condition on the true labels of rows $i,k$ at their respective tests. In each centered sum drop the other tested row at cost $O(\kappa)$. For every other row $j$ the two labels have uniform marginals and their transition between tests acts on centered functions by $\lambda_j$. Their pairs are independent across $j$. Thus the covariance of the reduced sums equals
\[
 \left(\sum_{j\notin\{i,k\}}\lambda_j c_{ij}c_{kj}\right)
 \frac1d\sum_{\ell}\langle h,v_\ell-\bar v\rangle\langle h',v_\ell-\bar v\rangle=o(\sigma^2),
\]
where $h,h'$ are the two fixed competitor differences. The last step uses Cauchy--Schwarz and the refined geometry. The sum of the two reduced variables has variance at most $(8+o(1))\sigma^2$, with independent row contributions bounded by $8\kappa$. On the intersection it exceeds $2-o(1)$. Bernstein's inequality gives $\Pr(E_i\cap E_k)\le d^{-13}$ after averaging the labels, since the limiting exponent is at least $4\cdot54/16=13.5$.

\paragraph{From a block to the first error.}
The first two inclusion-exclusion terms give probability at least $Nd^{-6.8}-\binom N2d^{-13}\ge Nd^{-6.8}/2$ of a witness in a stationary block. Reveal only the even blocks. By Appendix~\ref{app:mix}, the conditional success probability after an unobserved block is at least $Nd^{-6.8}/3$. Every witness forces DD to have erred by that time because it follows the clean trajectory up to its first error. The probability of no witness is at most
\[
 \exp[-\Omega(Hd^{-6.8}/w)] = \exp[-\Omega(d^{.175})].
\]
Restoring the geometry and schedule exceptions proves \cref{eq:rare}. For all sufficiently large $d$, $H+3Nd<R/2$, so $\Pr(F^c)\le e^{-\Omega(w)}$.

\subsection{Proof of Corollary~\ref{cor:own}}\label{app:own}

Exact-Diff makes the same prediction as DD on the same state but uses the true old label in the subtraction. By induction their states coincide before every step up to and including the first erroneous prediction. This proves pathwise equality of the first times and keys, including simultaneous censoring. Their updates at that step differ.

Consider a clean score vector $g=e_s+\xi$. A signed trigger implies either $g_2-g_->2\tau$ or $g_1-g_->1+2\tau$. In the first case at least one of the two highest indices differs from $s$. Comparing that score with the minimum yields $\max_{r,q}(\xi_r-\xi_q)>2\tau$, even if the minimum is $s$. The second case gives the same conclusion since the signal contributes at most one. This argument includes the faulting visit itself and does not assume a correct read.

For fixed $\tau\ge .62$ in the stated range, the mean and off-diagonal codeword terms are $o(1)$ on $\mathcal T$. The pair Bernstein bound in Appendix~\ref{app:mix} at $1.24-o(1)$ has limiting exponent at least $1.24^2\cdot54/(2\cdot4.0804)>10.15$. A union over the $H$ scheduled clean visits and fewer than $d^2$ ordered pairs costs at most $d^{-1.05}$. No conditioning on earlier read outcomes is involved. Except on this event, the geometry exceptions and $\{B>H\}$, both signed rules run from initialization follow DD through the update at $B$. In particular their own first error occurs on the same key at the same step, and their future states agree with their respective matched continuations. The exceptional probability is $o(1/d)$. Each window has at most $d$ errors, so the induced difference of means is $o(1)$, also after conditioning on observing the corresponding fault by $R/2$, since the missing probabilities are $o(1/d)$.

Exact-Diff always stays clean in coefficient space. On the event of Appendix~\ref{app:cool}, the clean score vector at every cooled target visit has coordinate error below $1/2$. Hence its fixed-window count is bounded by $L$ there. Using \cref{eq:budget} gives expectation at most $T_0+d\Pr(F\cap\good^c)=O(1)$. This reference uses privileged information for writing only.

\subsection{Uniform bounds before selecting the row}\label{app:start}

Write $f_r(\ell)=\langle v_r,v_\ell-\bar v\rangle$ and
\[
 x_{ir}=\sum_{j\ne i}c_{ij} f_r(y(j)),\qquad A_{ir}=\sum_{j\ne i}c_{ij}^2 f_r(y(j))^2 .
\]
The difference $Z_{ir}-x_{ir}$ is deterministic given the geometry and is $O(d^{-5/16})=o(\sigma)$ on $\mathcal T$. For a sufficiently large absolute $M_0$ independent of $d$ and $\tau$, with failure probability $o(d^{-2})$ the following holds over all rows and coordinates and every state through $H+3Nd$:
\begin{equation}\label{eq:start}
 |x_{ir}|\le M_0,\qquad A_{ir}\le4\sigma^2 .
\end{equation}
Indeed at each fixed state given typical geometry and schedule, the variance sum for $x$ is at most $2.04\sigma^2$ and each summand has magnitude at most $2d^{-7/16}$. The Bernstein exponent at $M_0$ divided by $\log d$ is asymptotically at least $54M_0^2/4.08$, which can exceed the degree of the polynomial union by any fixed constant. For $A$, the mean is at most $2.04\sigma^2$, each term lies in $[0,4d^{-7/8}]$, and the variance sum is at most $4d^{-7/8}$ times the mean. The corresponding tail is $e^{-\Omega(d^{7/8}\sigma^2)}$. Add $\Pr(\mathcal T^c)$ once. These estimates apply at the selected row without assigning it the distribution of an independent row.

\section{Refresh after a stopping time}\label{app:cool}

Give each row an independent rate-one Poisson clock from time zero and draw its replacement at each ring. Superposition gives the prescribed i.i.d.\ uniform sequence of keys. Write $\zeta_j$ for the $j$th ring of the combined process. Use the filtration of the revealed rings, geometry, labels and decisions. At a ring reveal the index and scores before drawing the fresh label. The event $B=j$ is determined at that intermediate stage. Thus $\zeta_B$ is a stopping time (on the event of a finite fault), and $F$ is already determined at the fault before the replacement draw. For formal use on all paths one can stop at $B\wedge\lfloor R/2\rfloor$ and restrict to $F$. The strong Markov property applies after completing the write. Measure subsequent time from this ring and suppress the target subscript $i_*$.

Over time $t$, the transition matrix of a true label is
\begin{equation}\label{eq:kernel}
 P_t=\rho(t)I+(1-\rho(t))\ind\ind^\top/d,\qquad \rho(t)=e^{-dt/(d-1)} .
\end{equation}
This follows by averaging the powers of the forced-change matrix over a Poisson count. Conditional on the present history and the next target waiting time, background rows use this kernel independently. Equivalently one may fix the future target clock alone and use \cref{eq:kernel} for each deterministic elapsed time. For the target's centered static coordinate after a delay $t$, the conditional mean and variance satisfy
\begin{equation}\label{eq:kernmom}
 \E[x_r(t)\mid\F_0]=\rho(t)x_r(0),\qquad
 \var(x_r(t)\mid\F_0)\le \rho(t)A_r(0)+2.04\sigma^2 .
\end{equation}
Indeed each squared summand has a retained part and a part from the uniform distribution. Centering the sum only lowers its second moment. The centered innovation summands have magnitude at most $4d^{-7/16}$.

Choose a constant $T_0$ so $e^{-T_0}\le .001$ and $e^{-T_0}M_0\le .0005$. Starting with \cref{eq:start} at the fault, after $T_0$ the absolute conditional mean of $Z_r$ is at most $.0005+o(1)$ and variance at most $2.044\sigma^2$. For each visit among the first $d$ after the fault whose time exceeds $T_0$, Bernstein bounds the probability of $|Z_r|>.49$ by $d^{-3.15}$ since
\[
 \frac{.489^2\cdot54}{2\cdot2.044}>3.15 .
\]
We condition on the target clock here solely to estimate this bad event. There are at most $d^2$ tests, regardless of coefficient recovery. The background used here consists of true labels, whose evolution is unaffected by the algorithm.

Let $L$ be the number of target visits through $T_0$. It has the Poisson law of mean $T_0$ after the stopping time, so $\Pr(L>\lceil\log d\rceil\mid F)=o(d^{-2})$ by the bound $(eT_0/k)^k$ at $k=\lceil\log d\rceil$. The first $d$ visits finish within $3Nd$ global steps after $B$ except with probability $e^{-\Omega(d)}$ by the binomial lower tail. On $F$ define $\good$ by the intersection of the following requirements:
\begin{enumerate}
\item $B\le H$, $\mathcal T$, \cref{eq:stable} for all five processes, and \cref{eq:start} through $H+3Nd$;
\item $L\le\lceil\log d\rceil$ and the visit-count bound just given;
\item $|Z_r|\le.49$ for all target coordinates at all visits numbered $L+1,\ldots,d$.
\end{enumerate}
The first two requirements ensure $\zeta_B+T_0$ precedes target visit $d$, hence its discrete state is also covered by \cref{eq:start}. Combining the unconditional exceptions and the estimates at admissible starting histories gives
\begin{equation}\label{eq:budget}
 \Pr(F\cap\good^c)\le d^{-1.15}+o(d^{-2})+e^{-\Omega(w)}=o(1/d).
\end{equation}
On $F\cap\good$ the extra term in \cref{eq:static} is $O(d^{-1/16})=o(\sigma)$, and at every one of these cooled visits $\norm{g-a}_\infty<1/2$. In what follows we construct probability bounds without conditioning on $\good$ and use \cref{eq:budget} only to transfer them to the actual process.

\section{The DD lower bounds}\label{app:lower}

\subsection{Residence time}

The first-error row starts with residual $e_u-e_b$. By Proposition~\ref{prop:waiting} and measurability of $F$ before the fresh draw,
\begin{equation}\label{eq:geom}
 \E[U_{\DD}\mid F]\ge \sum_{n=0}^{d-1}(1-1/(d-1))^n
 =(d-1)\left[1-\left(1-\frac1{d-1}\right)^d\right].
\end{equation}
Multiplying by $\Pr(F)\ge1-e^{-\Omega(w)}$ gives the unconditional $\Theta(d)$ bound because $U_{\DD}\le d$. This lower bound holds for any continuation with nonnegative erasures obeying \cref{eq:res}. It does not assert equality when the missing label first returns.

\subsection{Bounding the bias of the retained label}

Take histories on $F$ with $B\le H$, typical geometry and \cref{eq:start} at birth. Require that the fresh label at the fault differ from $b$, and $L=0$. The resulting starting event has probability $e^{-T_0}(1-o(1))$. The extra label restriction costs only $1/(d-1)$, and the no-arrival event is independent of background clocks. Conditional on such a birth history and $L=0$, the first target waiting time is $T_0$ plus a rate-one exponential and the subsequent gaps are independent rate-one exponentials. We impose no further restrictions on future target clocks or labels.

Let $s_n$ be the true label at the $n$th target visit and let $u_1=u$. While the residual has the prescribed form $e_{u_n}-e_b$, $s_n\ne b$, and DD chooses one of the two positive peaks, retain the other index for $u_{n+1}$, keeping the shared index when $s_n=u_n$. At a first violation or repair freeze the old index from then on. This extension satisfies $u_{n+1}\in\{u_n,s_n\}$ on all paths and is known before the draw of $s_{n+1}$. Write $x_{n,r}, A_{n,r}$ for the target quantities at that visit, $X_n=x_{n,u_n}$ and $X_n^+=x_{n,u_{n+1}}$.

Conditional on the elapsed target time and starting history, the summands in $A_{n,r}$ are independent, bounded by $4d^{-7/8}$, and have total mean at most $4\sigma^2$ by the mixture in \cref{eq:kernel}. Bernstein at $5\sigma^2$ and a union over $r$ give
\[
 \E\max_r A_{n,r}\le 6\sigma^2 .
\]
Indeed the exceptional probability is at most $d e^{-\Omega(d^{7/8}\sigma^2)}$ and the deterministic maximum is at most $4\sum_{j\ne i_*}c_{i_*j}^2$. For $r=s_n,s_{n+1}$ the external target label stream is independent of the background given the birth history and target clock. By \cref{eq:kernmom}, after averaging over the elapsed times,
\begin{equation}\label{eq:fixedlabel}
 \E x_{n,r}^2\le7\sigma^2+M_0^2\,3^{-(n-1)} .
\end{equation}
Here $\E\rho(\Delta)^2=(d-1)/(3d-1)<1/3$ and $\E\rho(\Delta)=(d-1)/(2d-1)<1/2$ for a fresh exponential gap $\Delta$. At least $n-1$ such gaps have elapsed.

We cannot use \cref{eq:fixedlabel} directly with $r=u_{n+1}$. Instead $(X_n^+)^2\le X_n^2+x_{n,s_n}^2$. Condition on the history after visit $n$, then integrate over its next gap to get
\begin{align*}
 \E X_{n+1}^2
 &\le \tfrac13\E (X_n^+)^2+\tfrac12\E\max_r A_{n,r}+2.04\sigma^2\\
 &\le \tfrac13\E X_n^2+9\sigma^2+M_0^2 3^{-n}.
\end{align*}
The initial $u_1$ is fixed by the birth history, giving $\E X_1^2\le M_0^2+7\sigma^2$. Iteration bounds the squared bias by $n M_0^2 3^{-(n-1)}$ in addition to at most $13.5\sigma^2$. Thus $\E X_n^2\le16\sigma^2$ for $n\ge\lceil3\log d\rceil$ and large $d$.

\subsection{A one-sided witness for each visit}

Fix $\lceil3\log d\rceil\le n\le\lfloor d/4\rfloor$. The probability that $s_1,\ldots,s_n$ all avoid $b$ is $(1-1/(d-1))^{n-1}>.7$. The next label avoids $b,u_{n+1}$ with conditional probability at least $1-2/(d-1)$. Markov's inequality using the preceding bounds gives, jointly with both events,
\[
 |X_n^+|\le40\sigma,\qquad |x_{n,s_{n+1}}|\le40\sigma
\]
with probability at least $1/2$ in total. For example the sum of the two second moments is at most $32\sigma^2$ for large $d$. This step does not require independence between the inequalities and label avoidance.

Only now reveal the next gap. With probability $1/(128\cdot40)$ it is at least $\log(128\cdot40)$. Set $s=s_{n+1}$, $u'=u_{n+1}$. The retained part of the centered static difference $x_{n+1,s}-x_{n+1,u'}$ then has magnitude at most $\sigma/64$. The remaining innovation $Y$ is a sum of independent centered variables conditional on the present history and that gap. Its variance $v^2$ satisfies
\[
 v^2\ge (1-\rho)\sum_{j\ne i_*} c_{i_*j}^2
 \var_{\ell\sim{\rm Unif}[d]}\langle v_s-v_{u'},v_\ell\rangle
 \ge (1-\rho)(.99N/d)(2-o(1))/d\ge\sigma^2.
\]
The first inequality uses the within-component variance of a mixture, and the second uses just the centered contributions of $\ell=s,u'$. Each centered term is bounded by $4d^{-7/16}=o(\sigma)$. Expanding the independent sum gives $\E Y^4\le3v^4+16d^{-7/8}v^2\le4v^4$. All moments here are conditional. By interpolation, $\E|Y|\ge v^3/(\E Y^4)^{1/2}\ge v/2$, so $\E(-Y)_+\ge v/4$. Splitting at $v/8$ and applying Cauchy--Schwarz gives
\[
 v/4\le v/8+v\sqrt{\Pr(Y<-v/8)},\qquad \Pr(Y<-v/8)\ge1/64 .
\]

Call the conjunction of the starting event, the label and projection conditions, the long gap and this negative innovation $W_n$. On $W_n\cap\good$ all visits through $n+1$ are cooled because $L=0$. The half-unit bound keeps the maximum within the positive support. Induction using \cref{eq:res} shows that before a hit of $b$ the survivor agrees with the actual DD residual, including merged peaks. Thus the artificial freezing rule has not taken effect. At visit $n+1$ the true and surviving labels are distinct and neither equals $b$. The local cross terms cancel as in \cref{eq:order}, leaving $-\langle v_s-v_{u'},v_b\rangle=O(\kappa)$. The background mean is $O(d^{-5/16})$ and the other residuals contribute $O(d^{-1/16})$. All three are $o(\sigma)$. The score difference in favor of the true label is at most $\sigma/64-v/8+o(\sigma)<0$. The visit counts toward $J_{\DD}$ since its negative coordinate is still present.

These are witnesses for distinct visits, with no independence assertion across $n$. Hence
\[
 \E J_{\DD}\ge \sum_n\Pr(W_n)-d\Pr(F\cap\good^c)
 \ge (e^{-T_0}-o(1))
 \frac{\lfloor d/4\rfloor-\lceil3\log d\rceil}{2\cdot128\cdot40\cdot64}-o(1).
\]
The inequalities $J_{\DD}\le Q_{d,\DD}\le d$ give both linear cost claims for DD.
\section{Signed corrections and the full observation window}\label{app:upper}

Fix one of the signed continuations and write $\epsilon=(1-\tau)/4>0$. Work first on $F\cap\good$. At birth $P=1$. At the end of the cooling period $P\le1+2L$ because no visit can add more than two. Every later target visit within the window satisfies \cref{eq:pairmargin}, so $P$ cannot increase. In particular, the set $S_0=\supp(m)\cup\{s\}$ defined just before the next target visit has size at most $2P+1\le3+4\lceil\log d\rceil$, since nonzero integer entries have absolute value at least one. Both this set and the true label $s$ are already determined at the start of the gap to that visit.

\subsection{Two accurate visits}\label{app:precise}

Call a cooled visit precise if $\max_{r\in S_0}|Z_r|<\epsilon$. On the good event, \cref{eq:static} then gives $|g_r-a_r|<2\epsilon$ at every nonzero coefficient. The other coordinates satisfy the half-unit bound. Hence positive and negative integer entries cross their respective signed thresholds. If $P(m)>0$ and $m_s<0$, \cref{eq:weak} gives a decrease. Otherwise $P(a)=P(m)>0$. If $a$ has at least two positive entries, both rules choose a signed candidate, which decreases $P$ by Lemma~\ref{lem:weak} and its proof.

If only one positive coefficient remains, its value is at least two. For Proj, $g_1-g_->3-4\epsilon>1+2\tau$ and the second coefficient is nonpositive with $g_2<1/2$, so $g_1-g_2>1$. Thus $h_2$ wins and decreases the mass. For ZSDC, $g_2<1/2$ excludes the signed branch. In the remaining case $m_s\ge0$, the sole positive coordinate is $s$, all positive mass of $m$ is there and the single subtraction leaves $m$ unchanged. The next label $s'\ne s$ either hits a negative entry of $m$ or creates a second positive coordinate in $m+e_{s'}$. A second precise visit therefore decreases the mass. This proves a decrease of at least one per precise pair while the starting mass is positive.

\subsection{Trials without future conditioning}

We bound how long these pairs take on the original process, before intersecting with $\good$. At the end of cooling or immediately after a subsequent visit, start one trial. Choose a constant $T_1$ with $e^{-T_1}M_0<\epsilon/4$. Declare the trial a virtual success if no window visit remains, if the geometry is atypical, if the current bounds in \cref{eq:start} fail at the target, or if the current support exceeds $3+4\lceil\log d\rceil$. These checks use only the history already exposed. Otherwise count success when the next gap is at least $T_1$ and at its end $\max_{r\in S_0}|Z_r|<\epsilon$. Inside the window each trial consumes one visit whether or not it succeeds, including virtual trials. Beyond it we append virtual trials as needed.

Conditional on an admissible history the gap is long enough with probability $e^{-T_1}$. For every specific such gap the magnitude of each conditional mean is below $\epsilon/2$ for large $d$ by \cref{eq:kernmom}. Variance is at most $6.04\sigma^2$, with summands bounded by $4d^{-7/16}$ after centering. Hence the probability of failure on any coordinate in $S_0$ is bounded in total by $O(\log d)d^{-c_\tau}=o(1)$ for some $c_\tau>0$ by Bernstein. At the first trial, the same exponential waiting law follows from independent Poisson increments after the stopping time $\zeta_B+T_0$. Using the conditional estimate again after the first visit of a pair, even for a changed support, gives a pair success probability of at least $p=(e^{-T_1}/2)^2$.

Let $M$ be the total number of pairs, including failed pairs, needed for $1+2L$ successes. Continue trials even after the first return to zero. When clean, the set to test is just $\{s\}$. At each pair boundary the conditional probability of waiting more than $k$ further pairs for a success is at most $(1-p)^k$, by iteration. Summing these conditional tails at successive success times gives
\[
 \E[M\mid\F_{\zeta_B+T_0}]\le(1+2L)/p\quad\text{on }F .
\]

\subsection{Permanence and truncation}

On $F\cap\good$ a clean cooled row has $a=e_s$ and $\norm{g-e_s}_\infty<1/2$. Its top prediction is $s$. ZSDC does not fire, and $g_2-g_-<1$ and $g_1-g_-<2$ exclude both signed projection candidates. The update gives $m^+=0$. No other edit changes this row's coefficients. Induction gives correct predictions and zero residual on every remaining visit. This conclusion need not hold for a return to zero before cooling ends.

If $L+2M\ge d$ then $U,Q_d\le L+2M$ by truncation. Otherwise all of the first $M$ pairs on $F\cap\good$ are real. Their successful pairs exhaust the mass by visit $L+2M$, and permanence rules out any later errors. Thus $U,Q_d\le L+2M$ in this case too, even allowing an error on the last repairing visit. Since $F$ is known by the first fault and $\E[L\mid F]=T_0$,
\begin{align*}
 \max\{\E U_A,\E Q_{d,A}\}
 &\le \E[\ind_F(L+2M)]+d\Pr(F\cap\good^c)\\
 &\le \Pr(F)\left[T_0+2(1+2T_0)/p\right]+o(1)=O_\tau(1).
\end{align*}
Finally $J_A\le U_A$. Dividing all unconditional cost bounds by $\Pr(F)=1-o(1)$ gives the conditional statements and completes \cref{thm:main}. The bound on $M$ is for the auxiliary trials. It is not a bound on the untruncated recovery time outside the good event.

\section{Extensions and distinctions}\label{app:extensions}

\subsection{From a specified birth rate to residual occupancy}

For a process with the same access and label laws and nonnegative erasures, suppose a designated birth can occur only at a clean selected row and leaves some coordinate $b$ strictly negative with the new label different from $b$. For example, the DD misprediction was neither the old nor the new label. Assume that at each step the probability of a designated birth conditional on a clean selected row is at least $p_0$ whenever that conditioning event has positive probability. This is an additional assumption. In particular, the first-fault theorem does not assert a dimension-independent $p_0$.

Let $d_t=\E D_t/N$ from clean initialization. Each birth at step $s$ forces a nonzero row at states $s,\ldots,s+\ell-1$, where $\ell$ counts the global steps through the first later visit having old label $b$. The visit count is one plus a geometric random variable of mean $d-1$. Intervisit times have mean $N$ independently of future label choices, so $\E\ell=Nd$. The conditional law of this lower-bound duration is the same at every designated birth. Intervals for a given row cannot overlap, since a second birth requires a clean row. For $\mu_m=\sum_{j=0}^m\Pr(\ell>j)$ and $r>m$, summing forced occupancy and using uniform selection gives
\[
 N\sum_{t=1}^r d_t\ge\mu_m p_0\sum_{s=1}^{r-m}(1-d_{s-1})
 \ge\mu_m p_0\left(r-m-\sum_{t=1}^r d_t\right).
\]
Move the last sum to the left, let $r$ tend to infinity and then $m$ to infinity. This yields $\liminf_{r\to\infty}r^{-1}\sum_{t=1}^r d_t\ge dp_0/(1+dp_0)$. No independence of births is needed. This is an occupancy bound only.

\subsection{Repeated writes at the half-unit threshold}

Here we give a separate stability result for ZSDC with $\tau=1/2$. At each visit, independently of the labels, geometry and schedule, force a change with fixed probability $\delta\in(0,1]$ and otherwise write the current label. Always execute the update. Set $R_\delta=\lfloor e^{\delta w/100}\rfloor$. With probability at least $1-e^{-c_\delta w}$, for every $t\le R_\delta$ we have $D_t\le w$, $\max_i P(m_i(t))\le20w^2$ and $\err_t\le2w/N$.

\begin{proof}
For a row and label $s$, define $W=0$ at $P=0$ and $W=2P-\ind\{m_s\ne P\}$ otherwise. A visit with $\norm{g-a}_\infty<1/2$ recognizes all positive and negative integer coordinates at threshold $1/2$. When the mass decreases, $W$ decreases by at least one. If the mass is positive and unchanged, the argument of Appendix~\ref{app:precise} gives $m_s=P$ and $m^+=m$. A label change then decreases $W$ by one, and a repeat preserves it. A clean row stays clean. Any other visit increases $W$ by at most five by Lemma~\ref{lem:weak}.

Use blocks of $Nw$ edits and call a visit exceptional here if $\norm{Z_i}_\infty>.49$. In every block every row has at most $2w$ visits and at least $\delta w/2$ changes except with probability $2e^{-\delta w/8}$ per block and row. Condition on a typical schedule and an independent change mask with these counts. At fixed times labels remain independent uniform. A block in stationarity contains an exceptional visit with probability at most $Nwd\,d^{-3.15}\le d^{-.02}$. The intervening-block mixing bound becomes $N(d-1)^{-\delta w/2}$. The parity argument in Appendix~\ref{app:mix} gives at most $\delta w/100$ exceptional blocks per sliding window of $w$ blocks, since $2^w(2d^{-.02})^{\lfloor\delta w/200\rfloor}=e^{-\Omega_\delta(w\log d)}$.

For the concurrency estimate in Appendix~\ref{app:delete}, use $v_r$ in place of $h_{rq}$ and the successive bounds $2.01,2.02,2.04$ in units $N/d$ for the mean squared weights, their realized sum and the squared vector norm. The deleted contribution is at most $wd^{-7/16}$. Each conditional tail is at most $d^{-3.15}$ by $.49^2\cdot54/(2\cdot2.04)>3.15$. The tuple counts for $2w$ blocks and for one state are now $\binom Nw(4w^2d)^w\le d^{(3.125+o(1))w}$ and $\binom Nw d^w\le d^{(2.875+o(1))w}$. Thus the same union argument applies through $R_\delta$, extending by $2w+2$ blocks for endpoint windows.

Before a first violation of the claimed bounds on $D$ or $W$, \cref{eq:static} makes every nonexceptional visit accurate to within half a unit. A row can first become nonzero only at an exceptional visit. Its initial partial block adds at most $10w$ to $W$. During any $w$ full blocks of continuous nonzero mass the net change in $W$ is at most
\[
 -(1-\delta/100)\delta w^2/2+10\delta w^2/100\le-.395\delta w^2 .
\]
This would exhaust the initial $10w$ for large $d$. Each current nonzero episode therefore intersects at most $w+1$ blocks, with $W\le10w(w+1)\le20w^2$. Its birth lies in the last $2w$ blocks or the first complete such window at the left boundary. The concurrency counts close the first-exit argument and give the dictionary error bound as before. Since $P\le W$, the assertion follows. A mask chosen from current scores need not preserve the product label law used here.
\end{proof}

\subsection{Independent injection and its different first visit}

Consider a separate experiment with stationary labels and one residual $e_u-e_b$ at a fixed target, where $u,b$ are uniform distinct labels excluding its current label $s$, independently of geometry. For ZSDC at $\tau=1/2$, the stopped count in the next $d$ visits has expectation $1/2+o(1)$. To see this, in the first $2Nd$ edits there are at least $d$ target visits except with probability $e^{-\Omega(d)}$. For all visited rows and score pairs the static difference cutoff $.985$ fails with probability at most $2Nd^3d^{-6.3}+e^{-\Omega(w)}=o(1/d)$ by \cref{eq:tail}. At the first target visit also impose the single-coordinate cutoff $.49$ on all its scores, costing at most $d^{-2.15}$ plus the geometry exception. These use the exogenous schedule and uniform initial labels before sampling the injected pair.

Up to the first target visit, the injection perturbs every background score difference by at most $4\kappa$. The pair margin on each clean background row keeps it clean by Lemma~\ref{lem:weak}. The first target visit has two positive peaks, both pass the gate, and the row clears exactly. The error is decided by comparing $s$ with $u$. In the ideal process with true background, exchangeability of $s$ and $u$ gives probability $1/2$ to either ordering. Ties have measure zero: given the target key, codebook and labels, the background inner products with that key are independent and atomless, and $\langle v_s-v_u,v_\ell\rangle\ne0$ almost surely for each $\ell$. The ideal comparison is defined without conditioning on the cutoff event. The stopped count differs from that indicator in expectation by at most $d$ times the exception probability, plus the vanishing probability of a tie or a missing visit. This calculation does not give a first-visit constant at the selected natural fault.
\section{Experimental protocols and additional results}\label{app:data}

\subsection{Simulation and statistics}

In all simulations we form unit directions by normalizing independent standard Gaussian vectors. The label generator draws a uniform integer among the other $C-1$ possibilities by skipping the current label. We use double precision and the C++17 standard library with \texttt{mt19937\_64}. A trial consumes its seed for keys, codewords, initial labels and then the edit stream. Matching always refers to runs at a given dimension. Standard-library distribution implementations and floating-point evaluation order may differ across platforms.

The simulator stores Gram matrices and integer residuals for accounting. Its score calculation uses
\[
 g_i=V^\top V\sum_j c_{ij}(e_{y(j)}+m_j).
\]
This has the same mathematical updates as \cref{eq:edit}. The simulator can generate a future draw in advance, but only the score vector enters the choice of $\erase$. The branch starts after executing the faulty DD step and uses the same subsequent key and label requests across methods. The logged residuals, oracle labels and error indicators are unavailable to the erasure rule.

\paragraph{Matched trial audit.}
The seed identifiers are 5101--5220 for each dimension. The stopped analysis and later fixed-window replay use the same seeds. For a trigger within the first $500N$ edits, we record $G$ with sentinel $d+1$ when there is no hit within the window. For each method we save $J,U,\ind\{T\le d\},Q_d$ and the number of post-recovery errors. We require the replay to reproduce the trigger step, affected row, label waiting time, stopped counts and recovery flags. At each branch endpoint we recompute target scores by summing codebook Gram rows in a different order and require maximum discrepancy below $10^{-9}$. In the additional 128-dimensional replay we recompute all row predictions just before each of the 128 target visits and compare the target summary to the original output. Figure~\ref{fig:intro} plots, through visit $j$, the seed average of $\sum_{n\le j}I_{n,\DD}$ and of $\sum_{n\le j}\err_{t_n-1}$ for target visit steps $t_n$.

\begin{table}[ht]
\centering
\caption{Stopped metrics on the triggered trials of \cref{tab:fork}. Within each triple the order is DD, ZSDC, Proj. $T>d$ counts DD runs still unrepaired at the end, whereas the next column counts DD residence times strictly exceeding the censored waiting bound. Both signed rules returned to zero in every triggered trial. The last column counts trials with at least one error after the first return to zero, including any subsequent fault.}
\label{tab:mechanism}
\begin{tabular}{rrrrrrr}
\toprule
$d$ & Trials & Mean $J$ & Mean $U$ & $T>d$ & $U>\min(G,d)$ & $Q_d>J$\\
\midrule
64  &118&11.16 / 0.81 / 0.64&42.60 / 4.25 / 3.31 &53&17&9 / 25 / 37\\
128 &120&24.27 / 0.63 / 0.47&83.07 / 3.13 / 2.36 &45&3&2 / 4 / 6\\
192 &120&37.35 / 0.49 / 0.33&123.07 / 2.90 / 2.18&47&2&0 / 2 / 1\\
256 &117&54.63 / 0.44 / 0.28&168.50 / 2.48 / 1.85&50&1&0 / 2 / 3\\
\bottomrule
\end{tabular}
\end{table}

For each dimension we resample the observed seed pairs with replacement 20,000 times, drawing as many pairs as observed faults. The reported percentile intervals are the $0.025$ and $0.975$ quantiles of the resampled mean differences. For DD minus Proj the corresponding $Q_d$ results are $10.37$ $[9.08,11.71]$, $23.91$ $[21.46,26.36]$, $37.02$ $[33.19,40.90]$ and $54.32$ $[48.59,59.81]$. These are pointwise intervals. Conditioning on a trigger by a finite deadline selects histories differently from $F$ in the limit theorem.

\paragraph{Stress test audit.}
The original stress panel used seeds 6101--6130 for seven settings and Exact-Diff. Table~\ref{tab:stress} adds six paired baselines from Appendix~\ref{app:gridres}. We update a score matrix in batches of at most 32, applying every pending update to a queried row before reading it. For the seven original self-read settings we reconstruct the final score matrix from integer counts, require all top predictions to match and check a maximum discrepancy below $10^{-7}$. Let $C_{am}$ count clean visits on seed $a$ for method $m$ and $H_{am}$ count signed triggers on those visits. We report $\sum_a H_{am}/\sum_a C_{am}$. This weights visits equally, so a failing run with few remaining clean rows contributes less than an equally long clean run. The same-score comparison uses only the ZSDC $0.75$ denominator and rescans those scores with alternative gates.

For survival counts we use two-sided 95\% Clopper--Pearson intervals. With $h$ survivors out of $n$, the limits are the $.025$ quantile of $\mathrm{Beta}(h,n-h+1)$ and the $.975$ quantile of $\mathrm{Beta}(h+1,n-h)$, using zero and one at the respective boundaries. The paired test conditions on discordant seeds. Under equal probabilities of the two directions, their count in one direction is binomial with success probability $1/2$. For ZSDC versus Proj at $.75$, at $.80$, and ZSDC $.75$ versus Proj $.80$, the discordance counts in the two directions are $(1,0)$, $(0,6)$ and $(0,0)$. We set the last $p$-value to one. Holm adjustment multiplies the smallest of the three by three.

\subsection{Additional checks under changed conditions}\label{app:sensitive}

We used seed identifiers 4001--4030 in a separate study with ZSDC only. The 15 configurations comprise 450 trajectories, including replays with a changed endpoint. At initialization and after each epoch we counted errors over all keys. Single-crossing runs stop at the first checkpoint below $90\%$ accuracy. Sustained-crossing runs stop at the fifth in a consecutive run of five such checkpoints. Runs that reach the horizon without the event are right censored. We use the first time the empirical survival fraction reaches $1/2$ or lower as the median crossing time. The two stopping criteria answer different questions.

\begin{table}[ht]
\centering
\caption{ZSDC sensitivity runs. $d$ here denotes the common key and value vector dimension, $C$ the number of labels. Each entry uses 30 seeds. Uniform forced changes and a spherical codebook are the defaults. A dash indicates that the sample median was not reached. All rows use single crossing except the last three.}
\label{tab:robust}
\begin{tabular}{lrrrrrrr}
\toprule
Setting & $d$ & $C$ & $N$ & $\tau$ & Epochs & Survivors & Median epoch\\
\midrule
Spherical &64&64&18&.50&2000&1&118\\
Spherical &128&128&62&.50&2000&30&---\\
Spherical &256&256&218&.50&2000&30&---\\
Repeat probability .50 &128&128&62&.50&2000&30&---\\
Uniform &128&256&288&.75&2000&22&---\\
Zipf &128&256&288&.75&500&5&243\\
Uniform &128&256&288&.50&500&0&1\\
VQ &64&64&18&.50&2000&0&1\\
Whitened VQ &64&64&18&.50&2000&0&114\\
Spherical &64&64&48&.50&2000&0&3\\
VQ &64&64&48&.50&2000&0&0\\
Whitened VQ &64&64&48&.50&2000&0&3\\
\midrule
Spherical, five crossings &64&64&18&.50&2000&28&---\\
VQ, five crossings &64&64&18&.50&2000&0&5\\
Whitened VQ, five crossings &64&64&18&.50&2000&28&---\\
\bottomrule
\end{tabular}
\end{table}

\paragraph{Observation time and access pattern.}
The first three rows of \cref{tab:robust} use the integer load in \cref{eq:scale}, for which $N<d$ at these dimensions. At $d=64$, two wrong answers in an 18-key dictionary suffice for a crossing. Only one run survives a single-crossing test through epoch 2,000 (95\% interval $0.08$--$17.22\%$), yet 28 survive the five-crossing test. In all 60 runs at $d=128,256$, some residual was observed even though no run crossed. The repeat condition independently chooses to rewrite the same label with probability $1/2$, still applying a full edit. Under the Zipf condition, key $i$ has probability $i^{-1}/\sum_{j=1}^N j^{-1}$. Relative to uniform requests at $\tau=.75$, 24 geometries crossed only under Zipf and one under both by epoch 500. The $22/30$ uniform survival fraction at epoch 2,000 has interval $54.11$--$87.72\%$. Table~\ref{tab:robust} weights keys equally. Appendix~\ref{app:traffic} separately evaluates requests.

\begin{figure}[ht]
\centering
\includegraphics[width=.96\linewidth]{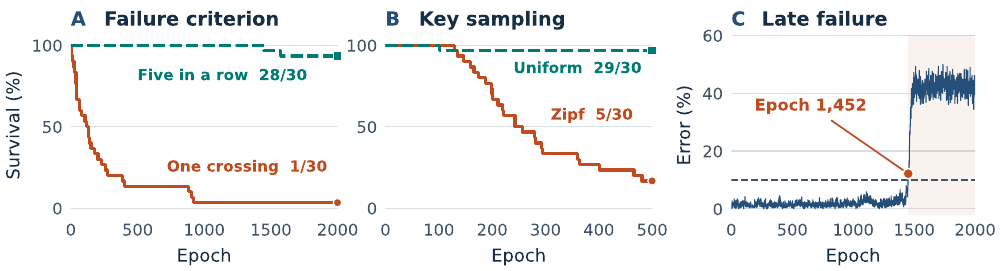}
\caption{Survival under two failure criteria on the same 18-key problem (A) and two request distributions at the stress load, $\tau=.75$ (B). Labels count survivors at the last epoch shown. (C) A separate ZSDC run (seed 904) first exceeds 10\% error at epoch 1,452.}
\label{fig:robust}
\end{figure}

\paragraph{A selected late failure.}
In a diagnostic run excluded from the survival cohorts, using seed 904 at the stress load and $\tau=.75$, the first checkpoint below $90\%$ came at epoch 1,452, with 35 misses, 98 nonzero rows and 22 rows of mass at least two. By epoch 1,479 all 288 rows had nonzero residual, including 282 with mass at least two. Panel C of Figure~\ref{fig:robust} uses the original stream.

\paragraph{A fitted codebook.}
We centered each feature of the first 1,400 observations in the optical digits dataset \citep{digits} distributed with scikit-learn \citep{sk}. We fitted 64 $k$-means centers using ten initializations and seed 2601. The raw vector-quantization (VQ) codebook normalizes each center to unit length. For regularized whitening, compute the SVD of the unnormalized center matrix and replace each singular value $s_j$ by $s_j/\sqrt{s_j^2+.01s_1^2}$, keeping both singular-vector matrices. Normalize each resulting row. Maximum off-diagonal cosine fell from $0.861$ to $0.544$. The 30 seeds share this single fitted geometry for each transformation. At 48 keys, the raw codebook already failed at initialization in 28 runs. These failures cannot be attributed solely to editing. Labels and keys remain synthetic.

\subsection{Reproduction checks and paired diagnostics}\label{app:repro}

\paragraph{Finite checks.}
For $d=3,4,5$ and zero-sum integer residuals of mass at most three, we checked the nonincrease and negative-coordinate implications of Lemma~\ref{lem:weak} on 329,832 combinations, including common shifts, tied coefficients, two perturbation schemes, and thresholds $.50,.55,.60,.75,.80,.99$. This is a finite check of the implementation. The analytic proof covers all score vectors satisfying \cref{eq:pairmargin}. In the 450 sensitivity trajectories, reconstructing terminal scores from integer residuals agreed on every top prediction with maximum absolute discrepancy below $4.2\cdot10^{-14}$.

\paragraph{Separating recurrence from residence.}
A trial can have $Q_d>J$ because of a single later misread. A stronger check is whether its total misreads even exceed the number of visits to the first coefficient return. At $d=64$ this occurred in 12 ZSDC and 9 projection trials. Hence replacing $Q_d$ by $U$ as a pathwise upper bound would fail in the experimental data. The mathematical bound in Appendix~\ref{app:upper} instead uses the end of the successful trial sequence and accounts for early recurrences during cooling.

\begin{table}[ht]
\centering
\caption{Paired diagnostics. The triples count seeds where DD has more, equally many, or fewer fixed-window errors than the indicated correction, in that order. The last two columns count violations of the conjectured but unnecessary inequality $Q_d\le U$ for the two signed rules. Every entry is conditioned on observing the first error.}
\label{tab:signs}
\begin{tabular}{rrrrrr}
\toprule
$d$ & Triggers & DD vs.\ ZSDC & DD vs.\ Proj & $Q_d>U$ (ZSDC) & $Q_d>U$ (Proj)\\
\midrule
64  &118&108 / 7 / 3 &111 / 6 / 1&12&9\\
128 &120&117 / 3 / 0 &118 / 2 / 0&2&3\\
192 &120&120 / 0 / 0 &120 / 0 / 0&0&0\\
256 &117&117 / 0 / 0 &117 / 0 / 0&0&1\\
\bottomrule
\end{tabular}
\end{table}

\paragraph{Archive guide.}
The accompanying code includes the raw seed summaries, simulation sources and figure scripts. The variable \texttt{K} in the fixed-window files is $Q_d$, \texttt{Tcap} is $U$, and \texttt{after} is $Q_d-J$. The sentinel for an unobserved first error is $B=0$ in the files. Such records have no continuation and are removed before computing any conditional means. This file convention is separate from the zero extension on $F^c$ in the theorem.

\begin{table}[ht]
\centering
\caption{Files for independent inspection. The trace and replay rows use previously sampled edit streams.}
\begin{tabular}{lll}
\toprule
File & Unit of observation & Used for\\
\midrule
\texttt{fork/fixed.csv} & Dimension and seed & Tables~\ref{tab:fork}, \ref{tab:mechanism} and \ref{tab:signs}\\
\texttt{fork/paired.csv} & Method and dimension & Paired intervals\\
\texttt{trace/trace.csv} & Seed, branch and visit & Figure~\ref{fig:intro}\\
\texttt{stress/stress\_data.csv} & Seed and rule & Table~\ref{tab:stress} and fixed scores\\
\texttt{robust/survival.csv} & Configuration and seed & Table~\ref{tab:robust}\\
\texttt{robust/epochs.csv} & Run and checkpoint & Crossing times\\
\texttt{extra/first.csv} & Load, dimension and seed & Tables~\ref{tab:fork}, \ref{tab:small} and \ref{tab:own}\\
\texttt{extra/panel.csv} & Setting, seed and rule & Tables~\ref{tab:ablate} and \ref{tab:traffic}, oracle and subsets\\
\texttt{tokens/tokens.csv} & Codebook, seed and rule & Table~\ref{tab:tokens}\\
\texttt{late/replay.csv} & Stream and checkpoint & Figure~\ref{fig:robust}C, stream 0\\
\texttt{tests/*.csv} & Trial or score summary & Tables~\ref{tab:stress}, \ref{tab:grid}, \ref{tab:over} and \ref{tab:gatecheck}\\
\bottomrule
\end{tabular}
\end{table}
\clearpage
\subsection{Controls for the direction of the correction}\label{app:controls}

Table~\ref{tab:ablate} uses the same seeds and workload as Table~\ref{tab:stress}. We exclude the five-seed pilot. All five rules start clean and share requests. Each corrected branch adds $k_i c^\top$ to its DD update when its own scores satisfy $g_2>.75$ and $g_-<-.75$. The second column specifies $c$. For the random pair, an independent generator seeded with the trial seed plus 589472 draws $j$ uniformly from the 255 indices other than $r_-$.

Adding $v_{r_-}$ alone increases the residual sum by one on each trigger. The mean correction uses $\bar v=256^{-1}\sum_r v_r$, so its coefficients sum to zero but can be fractional. The simulator tracks these coefficients in units of $1/256$. The random pair retains both integrality and zero sum. Thus the comparison tests whether these two invariants suffice without locating a second positive component.

Across the 30 seeds the ranges of final-50-epoch mean accuracy were $53.15$--$55.49$, $56.95$--$58.76$, $57.63$--$59.60$, $34.95$--$36.94$ and $98.02$--$99.11$ percent in table order. The gate denominator includes dirty rows, unlike the clean-visit denominator in Table~\ref{tab:stress}.

\subsection{Codebook geometry from pretrained token embeddings}\label{app:bert}

We replaced the spherical codewords with rows of the input embedding table of the two-layer, 128-dimensional uncased BERT checkpoint \texttt{google/bert\_uncased\_L-2\_H-128\_A-2} \citep{turc2019}. In vocabulary order, we selected the first 256 entries consisting solely of lowercase English letters. This deterministic subset includes single letters. We neither sampled words from a corpus nor used token frequencies. The three treatments use exactly the same token indices.

Let $X$ contain the selected rows and $X_c$ be their column-centered matrix. We normalized each row to unit length after applying one of three transformations. The first uses $X$, the second uses $X_c$, and the third uses regularized whitening. For the thin singular value decomposition $X_c=U\operatorname{diag}(s_j)W^\top$ with $s_1$ largest, the matrix before row normalization in the third treatment is
\[
 U\operatorname{diag}\left(\frac{s_j}{\sqrt{s_j^2+0.01s_1^2}}\right)W^\top .
\]
We kept the keys, initial labels, and edit requests of seeds 6101--6130 from Table~\ref{tab:stress} and ran all trajectories to epoch 500. The threshold was fixed at $.75$ for both signed rules. The 30 trials vary the simulated dictionary and stream, with a single fixed codebook per treatment.

\begin{table}[ht]
\caption{Pretrained codebooks at 288 keys. RMS and Max give the root mean square and maximum cosine over distinct codeword pairs. Initial accuracy is common to all three rules. For each rule we report the survivor count out of 30 and mean accuracy at epoch 500 across all trials. Both accuracies are percentages.}
\label{tab:tokens}
\centering
\begin{tabular}{lrrrrrrrrr}
\toprule
 & & & & \multicolumn{2}{c}{DD} & \multicolumn{2}{c}{ZSDC} & \multicolumn{2}{c}{Proj}\\
\cmidrule(lr){5-6}\cmidrule(lr){7-8}\cmidrule(lr){9-10}
Preprocessing & RMS & Max & Initial & Surv. & Final & Surv. & Final & Surv. & Final\\
\midrule
Unchanged & .139 & .904 & 93.65 & 0 & 41.44 & 0 & 40.39 & 0 & 36.74\\
Centered & .131 & .901 & 94.28 & 0 & 41.45 & 0 & 37.16 & 0 & 35.43\\
Centered and whitened & .072 & .674 & 99.84 & 0 & 60.49 & 30 & 98.94 & 30 & 98.88\\
\bottomrule
\end{tabular}
\end{table}

For two independent uniform unit vectors in $\mathbb{R}^{128}$, isotropy gives $\mathbb{E}\langle v_i,v_j\rangle^2=1/128$. The corresponding population RMS is $1/\sqrt{128}\approx .088$. Both the raw and centered codebooks exceed this benchmark, while the whitened codebook falls below it.

Only one trial started below $90\%$ with uncentered embeddings, and none did after centering. Thus initialization alone does not explain the lack of survivors. Centering reduced the mean off-diagonal inner product from $.055$ to $-.004$, almost identical to the whitened value, but left its RMS high. This comparison cannot isolate a causal effect of RMS because whitening changes the entire score distribution. It also changes the initial retrieval accuracy. For a fixed treatment and rule, the pointwise two-sided $95\%$ exact binomial intervals for $0/30$ and $30/30$ are $[0,11.57]\%$ and $[88.43,100]\%$. They quantify variation across simulated trials conditional on the selected codebook.
\clearpage
\section{First-error timing and additional controls}\label{app:extra}

\subsection{The key counts in the theorem}\label{app:bridge}

For each $d$ we used seeds 5101--5220 at both loads without resampling. Table~\ref{tab:small} takes $N$ from \cref{eq:scale} but extends the waiting budget because $R=1$ would preclude a fault by $R/2$. We monitored $500N$ edits, extended to $3{,}000N$ for $d=64,128$.

\begin{table}[ht]
\caption{DD faults at $N=\lfloor d^2/(54\log d)\rfloor$. The first count uses the same waiting budget in epochs as Table~\ref{tab:fork}. The last four columns give means on the subset triggered by the longer of the available budgets, with the same branch convention as Table~\ref{tab:fork}. A dash indicates no observed fault.}
\centering\label{tab:small}
\begin{tabular}{rrrrrrrrr}
\toprule
$d$ & $N$ & Hits by $500N$ & Epoch limit & Total hits & DD & ZSDC & Proj & Exact-Diff\\
\midrule
64 & 18 & 10 & 3000 & 37 & 8.19 & 0.81 & 0.54 & 0.03\\
128 & 62 & 2 & 3000 & 20 & 20.15 & 0.55 & 0.40 & 0.05\\
192 & 129 & 1 & 500 & 1 & 47.00 & 0.00 & 0.00 & 0.00\\
256 & 218 & 0 & 500 & 0 & --- & --- & --- & ---\\
\bottomrule
\end{tabular}
\end{table}

The single fault at $d=192$ gives little information about the conditional mean. The load ratio $54/26$ before rounding implies no fixed ratio of waiting times.

\subsection{Each rule's own first error}\label{app:ownruns}

\begin{figure}[ht]
\centering
\includegraphics[width=.90\linewidth]{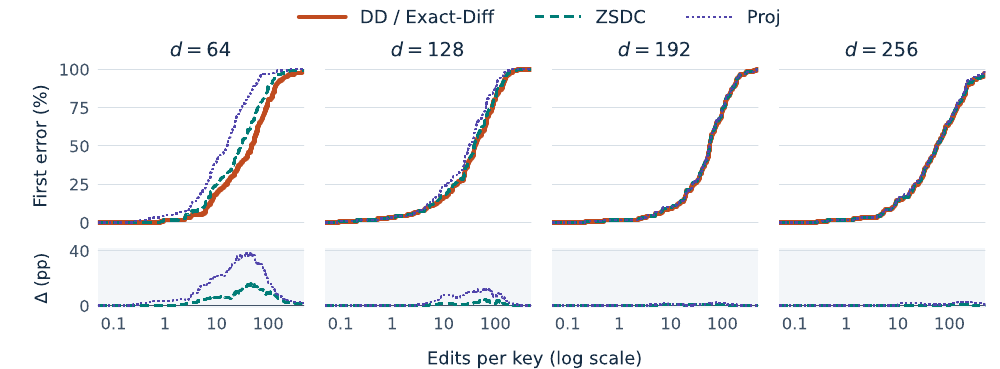}
\caption{First misread by elapsed edits per key at the higher load. Top, cumulative percentage of all 120 streams per dimension. Bottom, each signed rule minus DD in percentage points. Times below .05 epochs are pooled at the left. DD and Exact-Diff coincide.}
\label{fig:first}
\end{figure}

Figure~\ref{fig:first} uses all 120 shared streams per dimension, including censored runs.

At $d=64$, Proj fired strictly before DD's first error in 90 of 118 observed DD faults, versus 38 for ZSDC. Proj first erred earlier than DD in 69 of those 118 trials. This left shift is consistent with Section~\ref{sec:fromstart}: a clean score range $g_2-g_->2\tau$ can trigger Proj even when one of the two ZSDC thresholds fails. At $d=192,256$, Proj and DD first erred together in 114 of 120 and 114 of 117 cases. Corollary~\ref{cor:own} concerns the lower load in \cref{eq:scale}.

\begin{table}[ht]
\caption{First errors from initialization, higher load, $\tau=.75$. In each triple the order is DD, ZSDC, Proj. Exact-Diff shares the DD time and has the window cost in Table~\ref{tab:fork}. Medians use all 120 trials with administrative censoring. Each mean $Q^{\rm own}$ uses only the rule's observed faults. The last columns count signed runs with no trigger up to and including the DD fault, among trials where DD erred.}
\centering\label{tab:own}
\small
\begin{tabular}{rcccrr}
\toprule
$d$ & Observed & Median step & Mean $Q^{\rm own}$ & ZSDC & Proj\\
\midrule
64 & 118 / 119 / 120 & 1,776.5 / 1,111 / 591.5 & 11.68 / 1.25 / 0.88 & 79 & 25\\
128 & 120 / 120 / 120 & 5,268.5 / 5,019 / 4,015 & 24.43 / 0.65 / 0.38 & 103 & 66\\
192 & 120 / 120 / 120 & 15,426 / 15,384.5 / 15,328 & 37.35 / 0.49 / 0.31 & 117 & 103\\
256 & 117 / 117 / 118 & 25,950.5 / 25,950.5 / 25,588 & 54.63 / 0.46 / 0.30 & 116 & 111\\
\bottomrule
\end{tabular}
\end{table}

\clearpage
\subsection{What changes under skewed access?}\label{app:traffic}

Each key has weight $1/i$ before normalization. We replayed the Zipf streams from Table~\ref{tab:robust} with seeds 4001--4030, now continuing every rule through epoch 500 even after a failure. All ZSDC first crossings agree with the earlier runs. We report two averages over the same last 50 epochs. Dictionary accuracy gives every key one vote at each checkpoint. Request accuracy is the fraction of the $50\cdot288$ actual pre-write predictions that are correct. This latter statistic depends on when a key is queried as well as how often. Neither metric conditions on survival.

\begin{table}[ht]
\caption{Inverse-rank requests, 288 keys and 256 labels. Survival requires at least $90\%$ dictionary accuracy at every checkpoint, including initialization. The interval is pointwise exact at 95\%. Accuracy columns are percentages.}
\centering\label{tab:traffic}
\begin{tabular}{lrrrrr}
\toprule
Rule & Survivors & Interval (\%) & Epoch 500 & Dictionary, last 50 & Requests, last 50\\
\midrule
DD &0/30&[0, 11.57]&51.47&51.59&71.78\\
ZSDC .75 &5/30&[5.64, 34.72]&63.90&64.34&82.12\\
Proj .75 &18/30&[40.60, 77.34]&81.17&83.72&91.81\\
Exact-Diff &30/30&[88.43, 100]&99.71&99.59&99.54\\
\bottomrule
\end{tabular}
\end{table}

A rule can answer most requests correctly while leaving many dictionary entries unreliable. For example, Proj averaged over $90\%$ on the request stream, yet 12 trials crossed the dictionary threshold. Exact-Diff kept high accuracy by either measure. These are descriptive comparisons of a particular request distribution, outside the uniform-access theorem.

\subsection{Two further vocabulary subsets}\label{app:subsets}
We also sampled two subsets of 256 eligible tokens from Appendix~\ref{app:bert}, uniformly without replacement within each subset (NumPy seeds 8101 and 8102). We refitted the same regularized whitening separately and reused seeds 6101--6130. In each subset both signed rules had 30 survivors and DD had none. Mean final accuracies for DD, ZSDC and Proj respectively were $61.61$, $99.91$, $99.87$ percent on the first subset and $60.87$, $99.90$, $99.88$ on the second. These two follow-ups test whitened subsets only. They share a checkpoint and do not estimate variability across pretrained models.

\subsection{Replays and accounting}\label{app:checks}

The file \texttt{extra/first.csv} contains both loads. To avoid redundant work, the simulator follows the clean prefix and logs the first time each signed gate would fire. Without a trigger through the DD fault, the signed rule's own continuation is exactly its matched branch. If a gate fires, we replay that rule from the start with the same random stream. We do this even if DD does not fail by the cutoff. Every observed fault gets a full window of $d$ subsequent visits, even if that extends beyond the waiting budget. The reference trajectory for Exact-Diff uses the true dictionary and evaluates its scores at the DD fault and subsequent target visits. Table~\ref{tab:own} uses the middle two order statistics for the sample median. Censored times lie above them.

As a separate check, \texttt{extra/direct.cpp} ran all four methods from initialization at $d=128$, $N=129$ with no shared prefix computation. It maintained the score matrix incrementally, whereas the first simulator reconstructed each queried score from the coefficient residuals. All first-error times, key indices and window counts agreed over 120 seeds. Separately, the coefficient simulator reproduced all 475 original matched windows and five censored trials in Table~\ref{tab:fork}.

The file \texttt{extra/panel.csv} includes the direction controls, the Zipf replay, Exact-Diff and the two additional whitened codebooks. At the uniform stress load we checked DD and ZSDC against the original first crossings and terminal accuracies. A seed reused across rules or analyses supplies paired evidence.
\clearpage
\section{Fractional erasure, linear updates and threshold selection}\label{app:alts}

\subsection{A long wait with few prediction errors}\label{app:split}

\begin{proposition}[Splitting a false peak]\label{prop:split}
Start just after a natural DD fault and continue with uniform forced label changes. Use $(e_{r_1}+e_{r_2})/2$ when $g_2>3/4$ and $g_-<-3/4$, and $e_{r_1}$ otherwise. Let $\mathcal M$ be the event that $\|g-a\|_\infty<1/4$ at each of the next $d$ target visits. Under the post-fault law,
\[
 T\ge G,\qquad \E Q_d\le 1+\frac{d}{d-1}+d\Pr(\mathcal M^c).
\]
On $\mathcal M$, if a split occurs in the window, then $T>d$.
\end{proposition}

\begin{proof}
Nonnegativity gives $T\ge G$. On $\mathcal M$, start with $e_u-e_b$. For $s=u$ a single peak of height two wins, hard erasure leaves the residual unchanged and the label must change. For $s=b$ before splitting, hard erasure of $e_u$ clears the residual and the row stays clean. Otherwise the two unit peaks and the negative peak trigger a split, leaving $m^+=(e_s+e_u)/2-e_b$ at a cost of at most one mistake.

After the split, a label outside the negative support wins by a coefficient gap of at least $1/2$. The second score is below $3/4$, so hard subtraction preserves the residual. On the first hit of $b$ the negative entry cancels and the two half peaks remain. Subtracting the winner leaves $m=(e_v-e_w)/2$ for distinct $v,w$. Again, only a hit of the negative coordinate can cause an error. For $s=w$ we have $a=(e_v+e_w)/2$ and $g_2<3/4$, so
\[
 m^+=a-e_{r_1}=
 \begin{cases}
 m,& r_1=w\quad\text{(correct)},\\
 -m,& r_1=v\quad\text{(incorrect)}.
 \end{cases}
\]
Thus the half dipole persists, possibly with reversed signs. More generally, a hard update changes $m$ by an integer vector and preserves its fractional parts. No second split occurs under this margin, so $T>d$ on the stated paths. If the margin holds at every future visit, a split implies $T=\infty$.

For each visit, mark the unique negative coordinate of its incoming residual, or a dummy index if there is no unique one. The mark is determined before the preceding replacement label is drawn, including at the initial fault. Its chance of being that label is at most $1/(d-1)$, without conditioning on $\mathcal M$. On $\mathcal M$ charge all mistakes except a possible splitting error to such hits. Charge at most $d$ on $\mathcal M^c$ and take expectations.
\end{proof}

Theorem~\ref{thm:main} does not guarantee this quarter-unit margin. Outside it a later fractional subtraction can restore integrality. For example, at $s=w$ a new split over $v,w$ would subtract $a$ itself.

\paragraph{Does persistence occur in the stress test?}
We replayed Split at $.75$ with twice the residual stored as integers for auditing. At the first checkpoint below $90\%$ accuracy, a mean of $100.4$ of 288 rows had a noninteger entry, including $15.4$ pure half dipoles. Across 30 runs all 8,640 row instances eventually split. Only one returned to zero after splitting, after the run had crossed the threshold. All rows had fractional entries again at epoch 500. Fractional entries thus persisted across the Split runs. Under Equal, the active set can change on every visit.

\subsection{Competing updates}\label{app:grid}
All predictions remain top-one. Softmax uses $\erase_r\propto\exp(\beta g_r)$, normalized after subtracting the maximum logit. Equal sharing distributes one unit uniformly over $\{r:g_r>t\}$, reverting to DD for an empty set. Split denotes Proposition~\ref{prop:split}. Linear delta writes $S^+=S+\eta k_i(v_{s'}-S^\top k_i)^\top$, changing the queried scores by $\eta(V^\top v_{s'}-g)$. This scales both terms, so $\eta\ne1$ lies outside the unit-write model of Proposition~\ref{prop:waiting}.

\clearpage
\subsection{Local and dictionary outcomes on paired streams}\label{app:gridres}

After DD's first faulty write, each rule updates all keys on the streams of Table~\ref{tab:fork}. We use seeds 5101--5220 at $d=64,128$ and 5101--5130 at $d=192,256$, excluding only trials censored at $500N$. Stress uses all 30 clean starts of Table~\ref{tab:stress}.

\begin{table}[ht]
\centering
\caption{Mean $Q_d$ (sample sizes in parentheses), stress survival out of 30 and mean final accuracy (\%) at epoch 500 for $d=128,C=256,N=288$ in the stress columns.}\label{tab:grid}
\begin{tabular}{lrrrrrr}
\toprule
&\multicolumn{4}{c}{Errors after the same faulty write}&\multicolumn{2}{c}{Stress}\\
\cmidrule(lr){2-5}\cmidrule(lr){6-7}
Rule &64 (118)&128 (120)&192 (30)&256 (29)&Survival&Final\\
\midrule
DD & 11.68 & 24.43 & 32.07 & 53.55 & 0 & 53.55\\
ZSDC .75 & 1.47 & 0.68 & 0.57 & 0.45 & 30 & 98.65\\
Proj .75 & 1.31 & 0.53 & 0.40 & 0.38 & 29 & 97.19\\
Hybrid .75 & 1.44 & 0.68 & 0.57 & 0.45 & 30 & 98.63\\
\midrule
Softmax $\beta=8$ & 1.22 & 0.86 & 0.93 & 1.45 & 0 & 90.09\\
Softmax $\beta=16$ & 2.52 & 1.94 & 1.57 & 1.41 & 29 & 96.04\\
Softmax $\beta=32$ & 4.97 & 4.23 & 2.80 & 3.79 & 0 & 80.02\\
Softmax $\beta=64$ & 7.08 & 7.03 & 6.03 & 6.76 & 0 & 66.91\\
\midrule
Equal .50 & 8.78 & 11.44 & 14.43 & 17.28 & 0 & 75.03\\
Equal .75 & 6.94 & 5.37 & 3.00 & 2.48 & 0 & 67.12\\
Split .75 & 8.18 & 6.83 & 6.23 & 5.62 & 0 & 64.40\\
\midrule
Delta $\eta=.5$ & 5.62 & 10.81 & 21.20 & 38.41 & 0 & 70.17\\
Delta $\eta=1$ & 6.81 & 19.10 & 42.23 & 79.31 & 0 & 52.52\\
\bottomrule
\end{tabular}
\end{table}

At $d=128$ the paired softmax minus ZSDC differences in $Q_d$ were $0.18$ for $\beta=8$ and $1.27$ for $\beta=16$. Pointwise 95\% percentile intervals were $[-0.02,0.38]$ and $[0.99,1.56]$ (50,000 paired seed resamples). The $d=192,256$ means use smaller subsets than Table~\ref{tab:fork}. The stress DD entry is reused from Table~\ref{tab:stress}.

\paragraph{What must a single temperature achieve?}
On the ideal clean input $g=e_s$, the softmax mass outside $s$ is $L=(C-1)/(e^\beta+C-1)$. On a different input with positive peaks $s,u$ separated by $\Delta=|g_s-g_u|$, the smaller weight as a fraction of their combined weight is $1/(1+e^{\beta\Delta})$. For fixed $\epsilon,\delta\in(0,1/2)$ and $\Delta>0$, requiring $L\le\epsilon$ and a smaller share of at least $\delta$ therefore requires
\[
 \log\frac{(C-1)(1-\epsilon)}{\epsilon}\le\beta\le
 \frac{1}{\Delta}\log\frac{1-\delta}{\delta}.
\]
For $C=d$ and gaps of order $1/\sqrt{\log d}$, these two requirements eventually conflict. They are design goals, not necessary conditions for accurate prediction. A signed rule erases exactly one unit on a correct untriggered clean visit and can use a different action when two peaks compete.

On the 430,291 correctly classified clean snapshots of Appendix~\ref{app:cf}, mean off-label mass was $25.08$, $1.71$, $.25$ and $.08$ percent at $\beta=8,16,32,64$, respectively. On all 432,000 paired injections the fraction assigning at least a quarter of \emph{total} mass to each intended positive peak fell from $28.45\%$ to $20.41\%$, $10.50\%$ and $5.26\%$.

\paragraph{Hybrid.}
We take $h_2$ if $g_1>1+\tau$, $g_-<-\tau$ and $g_1-g_2>1$, and follow ZSDC otherwise. Uniform survival was 30/30 at $.75$ and 22/30 at $.80$. At $.75$ the hybrid used $h_2$ in only 224 of 4.32 million inverse-rank edits (Table~\ref{tab:traffic}). It survived 6/30 runs, versus 5/30 for ZSDC and 18/30 for Proj. Adding this branch alone did not recover the observed advantage of Proj.

The checks in \texttt{tests/} reproduce the selected DD and signed local counts and the original signed stress outcomes.

\clearpage
\subsection{Isolating the effect of background refresh with more keys than dimensions}\label{app:over}

At the smaller load in \cref{eq:scale}, natural faults become too rare for a short run to estimate their conditional cost. To isolate the comparison in \cref{eq:order}, we deliberately insert one error. We choose a uniform old label $u$, a uniform incorrect label $b\ne u$, and a replacement uniform outside $u$, independent of the geometry. The target thus starts with residual $e_u-e_b$. All other rows start clean and use true old labels to remain clean. We either freeze their contribution to the target scores at initialization or refresh it by applying the scheduled background edits. Both versions use exactly the same target labels and visits. The comparison changes only the background seen at the target. It removes both first-error selection and feedback from errors on other rows.

\begin{table}[ht]
\centering
\caption{Injected residual, 60 paired streams per dimension at the key counts in \cref{eq:scale}. Entries are mean mistakes on the next $d$ target visits. Only the first DD column freezes the background. Signed thresholds are $.75$. Equal divides one unit among scores above $.75$.}\label{tab:over}
\begin{tabular}{rrrrrrrr}
\toprule
$d$&$N$&Frozen DD&Refreshed DD&ZSDC&Proj&Equal&Softmax ($\beta=16$)\\
\midrule
384&458&4.85&67.22&.43&.43&1.47&1.30\\
512&778&5.08&93.23&.57&.57&1.43&1.47\\
768&1644&5.73&164.87&.62&.62&1.32&1.30\\
\bottomrule
\end{tabular}
\end{table}

By rotational invariance we fix the target key to the first basis vector and generate only its inner products with the remaining keys. We check the final background by direct summation. Seeds 9101--9160 vary both geometry and requests. The two fractional rules also keep the local cost low.

\subsection{A two-sided threshold diagnostic}\label{app:gates}

For an ideal clean sum with $C$ labels, fix a competitor $r\ne s$. Among the other $N-1$ rows let $L$ count labels equal to $r$. It has distribution $\operatorname{Bin}(N-1,1/C)$. Conditional on $L=\ell$, averaging over the geometry yields
\[
 \var(g_r\mid L=\ell)=v_1(\ell),\qquad
 v_j(\ell)=\frac{j+\ell}{d}+\frac{N-1-\ell}{d^2}.
\]
The target's own codeword contributes $1/d$. Each collision contributes $1/d$, each other term $1/d^2$. Cross terms vanish by the independent centered key inner products, even when labels repeat. For $g_s-1$ the corresponding variance is $v_0(\ell)$ with collisions counted against $s$. In a row with three distinct unit peaks of signs $+,+,-$, the noise on each of these three scores has variance $v_2(\ell)$ because the other two codewords both contribute.

For intuition only, replace all noise coordinates by independent Gaussians of variance $\sigma_g^2$. If $N\sim c d^2/\log d$ and $C/d\to\lambda\in(0,\infty)$, the pooled clean variance is asymptotic to $c(1+1/\lambda)/\log d$. The largest unrelated score is then near $\sigma_g\sqrt{2\log C}$. To keep both noise extremes below threshold while retaining the three active peaks with probability at least $q$, a guide for ZSDC is
\[
 \sigma_g\sqrt{2\log C}\ \lesssim\ \tau\ \le\
 1-\sigma_g\Phi^{-1}(q^{1/3}),
\]
where $\Phi$ is the standard normal cdf. The upper inequality targets passage of the three peaks only. It does not ensure that unrelated scores leave their ranks intact. At $C=d$ the leading lower scale in this surrogate is $2\sqrt c$ because of collisions.

\clearpage
\subsection{Measuring both sides of the tradeoff}\label{app:cf}
We replayed the uniform streams in Table~\ref{tab:stress} with perfect erasure. Before every tenth write starting at step one, we collected the clean scores $g$ and made a second vector
\[
 g'=g+V^\top(v_u-v_b),
\]
where $u,b$ are uniform ordered distinct labels excluding the current $s$, drawn independently of the score vector. This adds one distinct-peak residual to the target for the test alone. We recorded a false trigger on $g$ if the gate fired and an exact repair on $g'$ if the erasure equaled $e_s+e_u-e_b$. We discard both decisions. The experiment has 14,400 paired snapshots per seed, with substantial within-stream dependence.

\begin{table}[ht]
\centering
\caption{Percentages on 432,000 paired stress snapshots with no feedback. The Gaussian columns approximate clean ZSDC firing. The active column checks passage of the three intended peaks in the mixture approximation, ignoring competitors.}\label{tab:gatecheck}
\begin{tabular}{rrrrrrrr}
\toprule
 &\multicolumn{2}{c}{Gaussian clean}&\multicolumn{2}{c}{Measured clean}&\multicolumn{2}{c}{Exact repair}&Active\\
\cmidrule(lr){2-3}\cmidrule(lr){4-5}\cmidrule(lr){6-7}
$\tau$ & Pooled & Mixture & ZSDC & Proj & ZSDC & Proj & Mixture\\
\midrule
.50&33.06&42.63&38.850&62.870&88.69&88.85&97.65\\
.75&.00345&.03897&.131&.556&70.12&84.26&70.68\\
.80&.00030&.00665&.031&.153&59.87&79.00&58.88\\
\bottomrule
\end{tabular}
\end{table}

\paragraph{Computing the approximations.}
The pooled approximation uses separate variances $\E v_j(L)$ for each coordinate type. The mixture instead samples the collision count independently for each coordinate, retaining the conditional variances. Set $p=\E\Phi(-\tau/\sqrt{v_1(L)})$ and let $h,l$ be the upper and lower tail probabilities beyond $\tau,-\tau$ for a unit signal with noise variance $v_0(L)$ averaged over $L$. Among $C-1$ independent competitors, let $A_k$ be the probability of at least $k$ scores above $\tau$ and at least one below $-\tau$. Write $L_k(p)=\Pr(\operatorname{Bin}(C-1,p)\ge k)$. Then
\[
 A_k=L_k(p)-(1-p)^{C-1}L_k(p/(1-p)),\quad
 \Pr(\text{fire})=h A_1+(1-h-l)A_2+lL_2(p).
\]
The last column uses $[\E\Phi((1-\tau)/\sqrt{v_2(L)})]^3$. These approximations discard dependence and non-Gaussian tails. In particular both underestimate false triggers at the higher thresholds.

\paragraph{What this explains.}
At $.50$ both gates fire frequently even before any erroneous update can affect the background. At $.80$ the two-sided test is conservative enough to miss roughly two in five injected repairs, compared with one in five for projection. These diagnostics isolate a cost of increasing the threshold. Clean rows in Table~\ref{tab:stress} coexist with perturbed neighbors, whereas every background row here is clean. In particular the $38.85\%$ snapshot rate and the $49.26\%$ trajectory rate have different denominators and different score distributions.

The files \texttt{tests/over.csv} and \texttt{tests/probe.csv} contain the paired outcomes and per-stream counts.
\end{document}